\documentclass[letterpaper,twocolumn,10pt]{article}
\usepackage{usenix}

\usepackage{amssymb}

\usepackage{hyphenat}  \usepackage{xurl} 

\usepackage{tikz}
\usetikzlibrary{decorations.pathreplacing}
\usepackage{amsmath}
\usepackage{listings}
\usepackage{flafter}
\usepackage{xspace}
\usepackage{pifont}
\usepackage{cuted}
\usepackage{enumitem}
\usepackage{lipsum}
\usepackage{caption}
\usepackage{booktabs}
\usepackage{longtable}

\usepackage{amsfonts}

\usepackage{filecontents}

\usepackage{multirow}
\usepackage{graphicx}
\usepackage{filecontents}

\usepackage{todonotes}
\usepackage{soul}
\usepackage{hyphenat}

\usepackage{hyphenat}
\definecolor{maroon}{cmyk}{0, 0.87, 0.68, 0.32}
\definecolor{halfgray}{gray}{0.55}
\definecolor{ipython_frame}{RGB}{207, 207, 207}
\definecolor{ipython_bg}{RGB}{247, 247, 247}
\definecolor{ipython_red}{RGB}{186, 33, 33}
\definecolor{ipython_green}{RGB}{0, 128, 0}
\definecolor{ipython_cyan}{RGB}{64, 128, 128}
\definecolor{ipython_purple}{RGB}{170, 34, 255}
\definecolor{syellow}{HTML}{B58900}
\definecolor{sorange}{HTML}{CB4B16}
\definecolor{smagenta}{HTML}{D33682}
\definecolor{sviolet}{HTML}{6C71C4}
\definecolor{sblue}{HTML}{268BD2}
\definecolor{scyan}{HTML}{2AA198}
\definecolor{sgreen}{HTML}{859900}

\newcommand{\sys}{\ourwork}

\makeatletter
\renewcommand*{\@fnsymbol}[1]{\ensuremath{\ifcase#1\or \star\or \dagger\or \ddagger\or
   \mathsection\or \mathparagraph\or \|\or **\or \dagger\dagger
   \or \ddagger\ddagger \else\@ctrerr\fi}}
\makeatother

\providecommand{\relationnumber}[1]{\tikz[baseline=(n.base)]\node[circle, fill=black, text=white,
    inner sep=0pt, minimum size=1.2em, font=\scriptsize\bfseries] (n) {#1};}

\newcommand{\ourwork}{\textsc{ReFlex}\xspace}
\newcommand{\statematch}{\ifmmode\mathrm{StateMatch}\else\texttt{StateMatch}\fi}
\newcommand{\iomatch}{\ifmmode\mathrm{IOMatch}\else\texttt{IOMatch}\fi}
\newcommand{\loglegal}{\ifmmode\mathrm{LogLegal}\else\texttt{LogLegal}\fi}
\newcommand{\sendsclosed}{\ifmmode\mathrm{SendsClosed}\else\texttt{SendsClosed}\fi}
\newcommand{\logsrefine}{\ifmmode\mathrm{LogsRefine}\else\texttt{LogsRefine}\fi}
\newcommand{\eg}{\emph{e.g.},\xspace}
\newcommand{\ie}{\emph{i.e.},\xspace}

\makeatletter
\def\imod#1{\allowbreak\mkern10mu({\operator@font mod}\,\,#1)}
\makeatother


\def\compactify{\itemsep=0in \topsep=2pt \parsep=0.00in \partopsep=0pt
\leftmargin=2em}
\let\latexusecounter=\usecounter

\def\compactsortof{\itemsep=0in \topsep=2pt \parsep=0.00in \partopsep=0pt
\leftmargin=1.7em}

\def\compactsqueeze{\itemsep=0pt \topsep0pt \parsep=0ex \partopsep=0pt
\leftmargin=1.63em}

\ifx\normalpar\undefined
  \newcommand{\mypar}[1]{\vspace{2pt}\noindent\textbf{#1}}
\else
  \newcommand{\mypar}[1]{\paragraph{#1}}
\fi

\def\discretionaryslash{\discretionary{/}{}{/}}
{\catcode`\/\active
\gdef\URLprepare{\catcode`\/\active\let/\discretionaryslash
        \def~{\char`\~}}}\def\URL{\bgroup\URLprepare\realURL}\def\realURL#1{\tt #1\egroup}

\lstdefinelanguage{customcpp}[]{C++}{
    belowcaptionskip=1\baselineskip,
    breaklines=true,
    xleftmargin=\parindent,
    showstringspaces=false,
    basicstyle=\scriptsize\ttfamily,
    keywordstyle=\bfseries\color{purple!80!black},
    commentstyle=\itshape\color{green!60!black},
    stringstyle=\color{orange},
    }

\lstdefinelanguage{customcpp2}[]{C++}{
    language=[ANSI]C++, belowcaptionskip=1\baselineskip,
    keywords=[0]{in, TRANSACTION},
    keywordstyle=\bfseries\color{purple!80!black}, commentstyle=\color{green!60!black}, stringstyle=\color{orange}, numbers=left, numbersep=6pt, tabsize=2, showspaces=false, showstringspaces=false, breaklines=true, frame=lines, basicstyle=\ttfamily\footnotesize  }

\lstdefinelanguage{customgo}[]{Go}{
    belowcaptionskip=1\baselineskip,
    breaklines=true,
    xleftmargin=\parindent,
    showstringspaces=false,
    basicstyle=\scriptsize\ttfamily,
    keywordstyle=\bfseries\color{purple!80!black},
    commentstyle=\itshape\color{green!60!black},
    stringstyle=\color{orange},
    }

\definecolor{placeholderbg}{rgb}{0.85,0.85,0.85}

\lstdefinelanguage{customcpp}[]{C++}{
    belowcaptionskip=1\baselineskip,
    breaklines=true,
    xleftmargin=\parindent,
    showstringspaces=false,
    basicstyle=\scriptsize\ttfamily,
    keywordstyle=\bfseries\color{purple!80!black},
    commentstyle=\color{green!60!black},
    stringstyle=\color{orange},
    numbers=left,
    }

\newcommand{\para}[1]{\smallskip\noindent {\bf #1} }

\usepackage{enumitem}
\setlist[itemize]{leftmargin=*,topsep=2pt,itemsep=1pt,parsep=1pt}

\usepackage{titlesec}

\titlespacing*\section{0pt}{10pt plus 4pt minus 2pt}{6pt plus 2pt minus 2pt}
\titlespacing*\subsection{0pt}{10pt plus 4pt minus 2pt}{6pt plus 2pt minus 2pt}
\titlespacing*\subsubsection{0pt}{6pt plus 2pt minus 2pt}{2pt plus 2pt minus 2pt}

\everydisplay\expandafter{\the\everydisplay
  \setlength{\abovedisplayskip}{4pt plus 1pt minus 1pt}\setlength{\belowdisplayskip}{4pt plus 1pt minus 1pt}\setlength{\abovedisplayshortskip}{2pt plus 1pt}\setlength{\belowdisplayshortskip}{4pt plus 1pt minus 1pt}}

\usepackage{titling}
\posttitle{\par\end{center}\vspace*{-1em}}
\postauthor{\end{tabular}\vspace{-18pt}\end{center}}
\date{}

\begin{document}

\title{\bf
{\Large \sys: Verifying Real-World Distributed Systems in Rust
through Refinement}
}

\author{
    Zihao Zhang\textsuperscript{1} \quad
    Zeyu Yang\textsuperscript{1}\quad
    Omar Chowdhury\textsuperscript{1}\quad
    Tianyin Xu\textsuperscript{2}\quad
    Shuai Mu\textsuperscript{1} \\
    \normalsize \textsuperscript{1}Stony Brook University \quad
    \textsuperscript{2}University of Illinois Urbana-Champaign
}
\date{}

\maketitle

\begin{abstract}

\noindent
State machine refinement is a classic approach to formally verifying distributed systems.
Existing refinement-based verification techniques typically require implementations under 
verification to closely mirror the structure of their specifications.
Real-world systems, however, routinely break this
correspondence: performance optimizations such as batching, pipelining, and
asynchronous I/O can spread one specification action across multiple
steps in the code or combine multiple actions into one step, making refinement
difficult to establish.

We present \sys, a verification framework for proving that optimized distributed system 
implementations refine their abstract specifications, without forcing either to mirror the other's structure. 
\sys reasons over an implementation's semantic effects, using a specificational ghost log to record state updates and messages 
even when the effects of different actions are incomplete and interleaved. \sys establishes refinement through 
two global proof obligations: (1) the ghost log faithfully captures the implementation's execution effects, 
and (2) the recorded effects can be regrouped into a legal execution of the specification. To make these global 
obligations locally provable, \sys decomposes them into contracts on individual code steps and composes the 
resulting proofs across an execution. 
This decomposition enables AI-assisted proving while keeping the human audit surface small.

We build \sys on Verus and use it to verify six real-world Rust
systems across distributed databases, network stacks,
peer-to-peer systems, and dataflow systems, 
where developers only need to audit 0.5--2.2\% of proofs. 
During verification, we found 48 bugs (34 new), and the verified systems perform comparably to the originals.

\end{abstract}

\section{Introduction}
\label{introduction}

Real-world distributed systems are notoriously difficult to design and implement correctly.
Their behavior depends on message orderings, failures, and concurrent operations,
producing subtle bugs that are hard to find and reproduce.
Studies of cloud systems show that such bugs are common and can cause severe failures~\cite{cloud-bugs,network-partition-bugs},
while testing and model checking tools continue to uncover new ones in production systems~\cite{specula,themis,agora}.
Formal verification provides stronger correctness guarantees:
by proving that a system satisfies its safety properties across all
possible executions, it can rule out entire classes of bugs.

A classic approach to formally verifying distributed systems is state machine refinement.
Given an abstract protocol specification (\textit{spec} for short) in TLA~\cite{tla} 
that provably satisfies its safety properties, developers prove that every behavior 
of their implementation corresponds to one allowed by the spec.
IronFleet~\cite{ironfleet} and AutoMan~\cite{automan} 
make refinement tractable by structuring the implementation around the spec: 
each atomic action in the spec is implemented by a corresponding operation  (\eg a method or event handler) in the code.
This one-to-one correspondence lets developers prove refinement 
separately 
for each operation, yielding modular proofs that closely mirror the spec's structure.

Despite its elegance, this approach requires the implementation to take a specific shape dictated by the spec: 
IronFleet's implementations are hand-written to mirror their specs, and AutoMan's are generated from them. 
It is therefore not immediately clear how to adopt such approaches for verifying the distributed systems that 
developers already rely on, short of a substantial rewrite.
These systems rarely follow the spec's structure, and for good reasons.
They must manage storage, communication, and performance details that the spec deliberately abstracts away.
Optimizations such as batching, pipelining, and asynchronous I/O widen the gap further. 
Rewriting such systems to follow the spec would sacrifice the very optimizations that make them fast.

Take log replication in Raft~\cite{raft} as an example.
In the spec, a follower handles entries one at a time,
appending each entry to its log and acknowledging it in a single atomic action.
Real-world implementations instead process entries in batches for throughput:
the follower appends many entries to its in-memory log at once, persists them asynchronously,
and acknowledges them only after they are  durable.
Hence, one code step (\ie one execution of a code operation) 
performs part of many spec actions, and each spec action completes 
only across several code steps. Between those code steps, 
other operations can run and observe entries that are appended 
but not yet acknowledged. Concurrent threads can similarly interleave 
the code steps of different spec actions.

These intermediate states have no counterpart in the spec, so refinement can no longer be proved one operation at a time.
One could restore the correspondence from either side, but neither option is satisfactory:
enriching the spec with implementation details makes it less abstract and ties protocol reasoning to particular optimizations,
while restructuring the implementation is, as discussed above, impractical.
This raises a fundamental question:
\emph{Can we prove that an implementation refines its spec without restructuring either?}

In this paper, we answer this question affirmatively by designing, developing, 
and evaluating \sys, a framework for verifying that an existing distributed system refines its
verified TLA-style spec. 
The key insight behind \sys{}'s design 
is to establish refinement through the implementation’s \textit{semantic effects} rather
than its code structure.
We call this \emph{flexible refinement}. Instead of mapping each implementation state directly to a spec state~\cite{refinement-mappings},
the proof interprets the code’s semantic effects as a legal spec execution with the same observable behavior.
Every implementation execution must have such a spec execution.
This idea is inspired by serializability in transaction processing~\cite{Papadimitriou79}:
operations from different transactions may interleave, yet the execution is serializable if its effects are equivalent to those of a sequential execution.
Similarly, an implementation may interleave the effects of different spec actions and still refine the spec,
as long as these effects can be interpreted as a legal sequence of spec actions.

We realize the above key insight with a \emph{ghost log}: an append-only record of the 
code's spec-relevant effects, such as state changes and communication. 
\emph{The log exists only for verification and is erased at compilation}. It records 
each effect when the code produces it, even before the corresponding spec action 
completes. In the Raft example, the ghost log first records the appends to the 
follower's log and later the acknowledgements. Although effects of other spec 
actions may be recorded in between, the proof regroups the recorded effects 
by spec action (one append-and-acknowledge per entry) and shows that 
they form a legal execution of the spec.

\sys reduces refinement to two global proof obligations:
(1) the ghost log faithfully records the implementation's 
effects, and
(2) the recorded effects can be regrouped into a legal execution of the spec.
While these obligations concern the entire execution,
\sys makes their proofs local by decomposing them into contracts on individual code steps.
Each contract states what a step must preserve;
proving every step against its contract and composing the resulting proofs
establishes both obligations, and thus refinement, for all executions.
The same approach extends to concurrent code with shared state protected by mutexes and read-write locks.

Beyond making the obligations provable, this decomposition brings two practical benefits.
First, it turns proof construction into many local tasks, each confined to a single code step and its contract.
Such self-contained tasks are well suited to AI agents,
which are increasingly capable of constructing proofs for systems code~\cite{autoverus,verusage}.
Second, the contracts make the resulting proofs \emph{human-auditable}.
As the verifier checks each proof against its contract,
developers need not inspect or trust AI-generated proofs.
Instead, they audit how the verification model captures the implementation's
actual inputs and outputs.
In our case studies, this audited surface is 
at most 
a few hundred lines, approximately 0.5--2.2\% of the proof code.

We implement \sys in Verus~\cite{verus,verus-sosp}
    and apply it to six widely used Rust systems
    spanning consensus, transactions, networking, peer-to-peer communication,
    and dataflow processing.
These include TiKV's raft-rs~\cite{raft-rs} and transaction layer~\cite{tikv},
OpenRaft~\cite{openraft}, smoltcp~\cite{smoltcp}, libp2p
Kademlia~\cite{libp2p-kad}, and Timely~\cite{timely-dataflow,naiad}.
Our verification efforts uncovered 48 bugs, including 34 new ones.
The verified implementations retain performance comparable to the original
    ones, demonstrating that refinement verification with \sys does not require sacrificing the optimizations of real-world systems.

\section{Background}\label{sec:background}

\subsection{State-machine specifications}\label{sec:tla-specs}

Distributed systems can be modeled as state machines, where nodes take steps
in response to messages, timeouts, or local operations.
A TLA-style spec~\cite{tla,tla-book} describes these machines using
state variables and actions. An execution is a sequence of states, and each
transition from one state to the next is a \emph{step}. $Init$ defines the
initial states, and $Next$ defines the allowed steps. Each action in $Next$
relates the states before and after a step, specifying its conditions, state
changes, and outputs. A step allowed by an action is a \emph{spec step},
i.e., one occurrence of that action.

A distributed spec includes the nodes' states and a network model.
Executions start in $Init$ states and interleave the nodes' steps under the
model's network and failure rules, such as an asynchronous network that may
delay, reorder, or lose messages.
This model captures protocol behavior while omitting
implementation details such as memory layout and buffer management, allowing
protocol correctness to be reasoned about independently of these choices.

In this paper, we express TLA-style specs in Verus~\cite{verus}
so that the same verifier can reason about both the spec and its implementation.
Figure~\ref{fig:straightforward-spec} shows a simplified Raft action,
\texttt{HandleAppendEntries}, expressed in Verus.
The state in this example is a sequence of log entries.
Given an \texttt{AppendEntries} message containing one entry, the action
describes appending it and sending an acknowledgement in a single atomic step.

\begin{figure}[!h]
\input{Figure/append-entries-spec}
\caption{The running example's TLA-style spec in Verus.}
\label{fig:straightforward-spec}
\end{figure}

This paper focuses on safety properties, which must hold in every reachable spec state.
For example, Raft requires that different replicas never apply different
commands at the same log index~\cite{raft}. Such properties can be proved using
an inductive invariant $Inv$ that holds initially, is preserved by every step,
and implies the desired property.

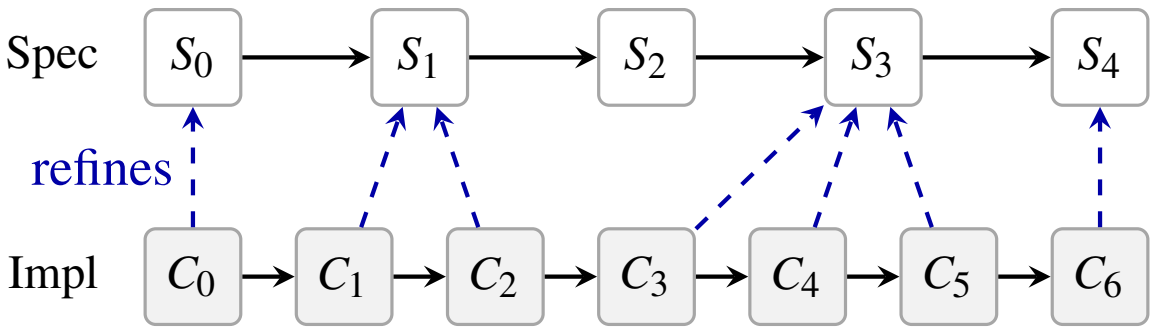
\begin{figure}[t]
\centering
\begingroup
\begin{tikzpicture}[
  >=stealth,
  font=\small,
  state/.style={draw=gray!70, semithick, rounded corners=2pt, minimum width=18pt,
                minimum height=18pt, inner sep=2pt},
  transition/.style={->, thick},
  match/.style={->, dashed, thick, draw=blue!65!black},
  rowlabel/.style={anchor=east, font=\small}
]
  \node[rowlabel] at (1.4,1.45) {Spec};
  \node[rowlabel] at (1.4,0) {Impl};

  \foreach \i/\x in {0/1.9,1/3.4,2/4.9,3/6.4,4/7.9} {
    \node[state] (h\i) at (\x,1.45) {$S_{\i}$};
  }
  \foreach \i/\x in {0/1.9,1/2.9,2/3.9,3/4.9,4/5.9,5/6.9,6/7.9} {
    \node[state, fill=gray!10] (l\i) at (\x,0) {$C_{\i}$};
  }

  \foreach \a/\b in {0/1,1/2,2/3,3/4} {
    \draw[transition] (h\a) -- (h\b);
  }
  \foreach \a/\b in {0/1,1/2,2/3,3/4,4/5,5/6} {
    \draw[transition] (l\a) -- (l\b);
  }

  \draw[match] (l0) -- node[midway, left, font=\normalsize, text=blue!65!black] {refines} (h0);
  \foreach \l/\h in {1/1,2/1,3/3,4/3,5/3,6/4} {
    \draw[match] (l\l) -- (h\h);
  }
\end{tikzpicture}
\endgroup
\caption{Refinement mapping. An implementation step may correspond to
zero or more spec steps.}
\label{fig:state-machine-refinement}
\vspace{-1mm}
\end{figure}

\begin{figure}[t]
\input{Figure/straightforward-implementation}
\caption{A straightforward implementation of the running example in Verus.
The function contract is shown in purple.}
\label{fig:straightforward-impl}
\end{figure}

\subsection{Refinement-based verification}\label{sec:state-machine-refinement}

\textcolor{black}{\emph{Refinement}-based verification requires each implementation execution 
to have a legal spec execution with the same externally observable behavior.
The implementation therefore inherits the spec's safety guarantees
about observable behavior.}
\textcolor{black}{To establish refinement, the corresponding spec execution must satisfy
two requirements.}

\mypar{Observation preservation.}
The spec execution must preserve the implementation's externally
observable behavior. In Figure~\ref{fig:state-machine-refinement},
the two executions must produce the same observations.

\mypar{Execution legality.}
\textcolor{black}{The corresponding execution must be allowed by the spec: it must
start in a state satisfying $Init$, and each subsequent step must satisfy
the $Next$ relation.}

A standard way to establish these requirements is through a refinement
mapping~\cite{refinement-mappings}, which interprets each implementation state $c$ as
a spec state $s=\mathrm{view}(c)$.
For example, the view function maps the
implementation's concrete \texttt{entries} data structure to the spec's abstract
sequence.
In Figure~\ref{fig:state-machine-refinement}, the dashed
arrows map implementation states to states in a candidate spec execution.
The proof shows that each initial implementation state maps to a state
satisfying $Init$, as $C_0$ maps to $S_0$.
Each implementation step, or \emph{code step} (e.g., a function call in the
running example), must then extend the candidate
execution with zero or more legal spec steps connecting the views of its
pre- and post-states.
For example, $C_1\to C_2$ maps to $S_1$ at both ends, leaving the spec state
unchanged, a \emph{stuttering} step. The step $C_2\to C_3$ corresponds
to $S_1\to S_2\to S_3$.

We state these two requirements at the level of executions rather than
individual steps because the ghost-log proof in \S\ref{sec:ghost-log-refinement}
establishes legality without a step-by-step correspondence.

\begin{figure}[t]
\centering
\resizebox{\columnwidth}{!}{\begin{tikzpicture}[
  >=stealth, x=1.03cm, font=\small,
  st/.style={circle, draw, inner sep=1pt, minimum size=15pt, font=\Large\boldmath},
  tr/.style={->, thick},
  lbl/.style={font=\large, inner sep=1pt},
  ilbl/.style={font=\fontsize{13}{15}\selectfont, inner sep=1pt,
               above=9pt, align=center},
  sub/.style={font=\large, inner sep=1pt, align=center, text=black!75},
  row/.style={anchor=east, font=\Large},
  map/.style={->, dashed, very thick, black!65}
]
  \node[row] at (-0.35,2.6) {Spec};
  \foreach \i in {0,...,4} {
    \node[st] (s\i) at ({2.5875*\i},2.6) {$S_\i$};
  }
  \foreach \a/\b/\i in {s0/s1/1, s1/s2/2, s2/s3/3, s3/s4/4} {
    \draw[tr] (\a) -- node[lbl,above=8pt] {$\mathrm{HAE}(e_\i)$}
      node[sub,below] {$\mathrm{append}_\i$\\\textcolor{blue!65!black}{$\mathrm{ack}_\i$}} (\b);
  }

  \node[row] at (-0.35,0) {Impl};
  \node[st] (c0) at (0,0) {$C_0$};
  \node[st] (c1) at (3.45,0) {$C_1$};
  \node[st] (c2) at (6.90,0) {$C_2$};
  \node[st] (c3) at (10.35,0) {$C_3$};
  \draw[tr] (c0) -- node[ilbl]
    {\texttt{append($e_1..e_2$)}} (c1);
  \draw[tr] (c1) -- node[ilbl]
    {\texttt{append($e_3..e_4$)}} (c2);
  \draw[tr] (c2) -- node[ilbl]
    {\texttt{flush;}\\\textcolor{blue!65!black}{\texttt{ack(2); ack(4)}}} (c3);
  \draw[map] (c0.north) -- (s0.south);
\end{tikzpicture}}
\caption{Optimized code execution. \textit{At $C_1$ and $C_2$, entries have
been appended but not acknowledged. At $C_3$ and $S_4$, the entries agree,
but the send histories differ. HAE denotes \texttt{HandleAppendEntries}.}}
\label{fig:batching-mismatch}
\end{figure}
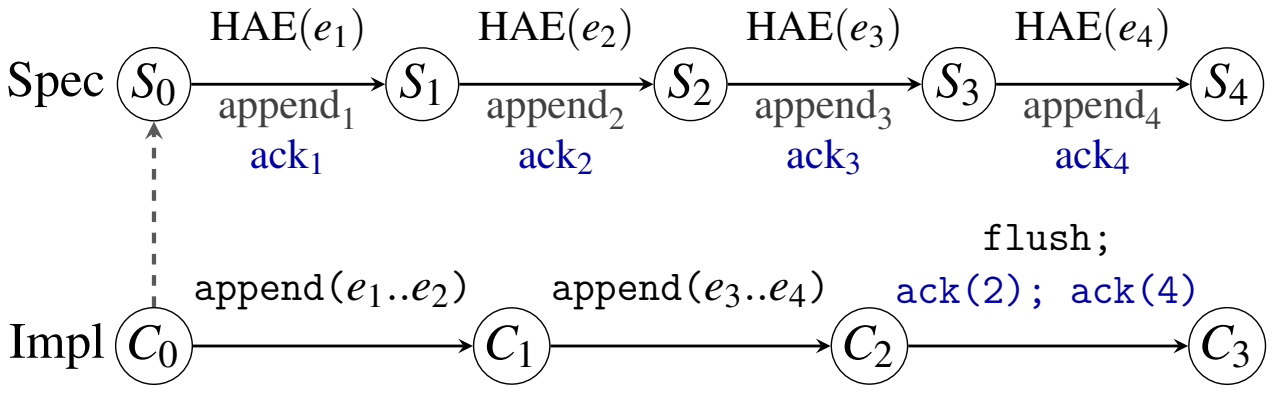

A straightforward way to obtain this mapping is to implement each spec action as a function.
The proof then shows that the views of each function's pre- and post-states
satisfy the action's predicate. Therefore, each function call corresponds to
exactly one spec step, a simple case of the mapping in
Figure~\ref{fig:state-machine-refinement}.
Figure~\ref{fig:straightforward-impl} illustrates this approach for the action in
Figure~\ref{fig:straightforward-spec}. In Verus, \texttt{self@} denotes the
implementation state's logical view. The purple \texttt{ensures} clause
requires the views before and after the call (\texttt{old(self)@} and
\texttt{final(self)@}), the input message, and the returned reply to satisfy
\texttt{HandleAppendEntries}.
The action predicate constrains both the state transition
and the returned reply, providing the per-step checks for execution legality
and observation preservation.
IronFleet~\cite{ironfleet} and AutoMan~\cite{automan}
use this approach to prove that implementations refine their specs.

\section{Key Idea: Ghost-Log Refinement} \label{sec:ghost-log-refinement}

The straightforward refinement approach in the previous section assumes that the implementation
mirrors the spec's structure, with each spec action implemented by a
corresponding code operation.
Real-world systems often break this assumption: performance optimizations can
split, batch, or interleave the operations implementing spec actions.
In this section, we first examine how such optimizations challenge refinement verification,
then introduce the ghost log to bridge the gap, and finally show that
the resulting proof is sound.

\subsection{Why optimizations complicate refinement}
\label{sec:refinement-in-practice}

Consider batching, a common optimization in which one function call
performs parts of many spec steps, and each spec step completes only across
several calls.
In the running example's spec (Figure~\ref{fig:straightforward-spec}), an
action appends one entry and sends an acknowledgement in a single atomic step.
Figure~\ref{fig:batching-mismatch} shows an execution of an optimized
implementation of this action.
Each append call adds a batch of entries to the in-memory entry sequence.
A later call flushes entries from multiple batches to disk with one fsync, and
then sends one acknowledgement per batch.
Deferring persistence lets multiple batches share one flush and allows other
requests to be processed before the acknowledgements are sent.

This optimization creates two difficulties for refinement.
First, splitting spec actions across multiple code steps complicates the
proof of \emph{execution legality} in \S~\ref{sec:state-machine-refinement}.
In Figure~\ref{fig:batching-mismatch}, $C_1$
contains entries $e_1,e_2$ and $C_2$ contains all four entries, but neither
state has produced any acknowledgements. The spec states $S_2$ and $S_4$
have the same entries, but reaching them also produces two and four
acknowledgements, respectively.
Each append call thus performs only part of
several spec steps, one per entry, leaving their acknowledgements to a later call.
Proving refinement using the direct mapping in \S\ref{sec:state-machine-refinement}
turns out to be hard because it requires a single view function that accounts for many
possible intermediate states and maps them to corresponding spec states, and
these intermediate states may be produced by different combinations of partially
completed spec steps.

Second, the mismatch is not confined to intermediate states: batching
also changes the observable behavior itself, i.e., the messages the node sends
to others. Once all four entries are persisted and acknowledged, $C_3$ and $S_4$
contain the same entries. However, the spec sends
$[\mathit{ack}_1,\mathit{ack}_2,\mathit{ack}_3,\mathit{ack}_4]$, while the
implementation sends only $[\mathit{ack}_2,\mathit{ack}_4]$.
Although batching intuitively implements the same protocol,
the send histories differ. If sends are the observations being
preserved, these different send histories violate \emph{observation preservation} in \S~\ref{sec:state-machine-refinement},
so the implementation does not refine the spec.

\begin{figure}[t]
\centering
\makebox[\columnwidth][c]{\hspace*{-0.5mm}\resizebox{1.17\columnwidth}{!}{\begin{tikzpicture}[
  >=stealth, x=1.00cm, font=\small,
  st/.style={circle, draw, inner sep=1pt, minimum size=15pt, font=\Large\boldmath},
  tr/.style={->, thick},
  lbl/.style={font=\Large, inner sep=1pt},
  ilbl/.style={font=\fontsize{15.5}{18}\selectfont, inner sep=1pt,
               above=9pt, align=center},
  row/.style={anchor=east, font=\Large},
  ev/.style={draw, rounded corners=1.5pt, inner sep=0.3pt,
             minimum height=14pt, font=\Large},
  e1/.style={ev, fill=blue!12},
  e2/.style={ev, fill=orange!20},
  e3/.style={ev, fill=green!16},
  e4/.style={ev, fill=purple!12},
  extra/.style={densely dashed},
  map/.style={->, dashed, thick, black!65},
  note/.style={font=\fontsize{13.5}{15}\selectfont, fill=white, inner sep=2pt},
  ioblock/.style={draw=blue!50!black, fill=blue!4, rounded corners=2pt,
                  minimum width=4.05cm, minimum height=0.58cm,
                  inner sep=2pt, font=\Large},
  relation/.style={circle, draw=black, fill=black, text=white, inner sep=1pt,
                   minimum size=13pt, font=\normalsize\bfseries}
]
  \node[row] at (-0.35,4.0) {Spec};
  \foreach \i in {0,...,4} {
    \node[st] (s\i) at ({3.15*\i},4.0) {$S_\i$};
  }
  \foreach \a/\b/\i in {s0/s1/1, s1/s2/2, s2/s3/3, s3/s4/4} {
    \draw[tr] (\a) -- node[lbl,above=8pt]
      {$\mathrm{HAE}(e_\i)$} (\b);
  }

  \node[row] at (-0.35,2.65) {grouped};
  \foreach \i/\x in {1/0, 2/3.15, 3/6.30, 4/9.45} {
    \node[e\i] at ({\x+0.525},2.65) {\scalebox{0.88}[1]{$\mathrm{recv}_\i$}};
    \node[e\i] at ({\x+1.575},2.65) {$\mathrm{app}_\i$};
  }
  \node[e1,extra] at (2.625,2.65) {$\mathrm{ack}_1$};
  \node[e2]       at (5.775,2.65) {$\mathrm{ack}_2$};
  \node[e3,extra] at (8.925,2.65) {$\mathrm{ack}_3$};
  \node[e4]       at (12.075,2.65) {$\mathrm{ack}_4$};
  \foreach \l/\r/\x in {0/3.10/1.575, 3.15/6.25/4.725,
                         6.30/9.40/7.875, 9.45/12.55/11.025} {
    \draw[decorate,decoration={brace,amplitude=3pt}]
      (\l,2.98) -- (\r,2.98);
    \draw[map] (\x,3.12) -- (\x,3.9);
  }

  \node[row] at (-0.35,1.35) {ghost log};
  \foreach \i/\x in {1/0, 2/2.10, 3/4.20, 4/6.30} {
    \node[e\i] at ({\x+0.525},1.35) {\scalebox{0.88}[1]{$\mathrm{recv}_\i$}};
    \node[e\i] at ({\x+1.575},1.35) {$\mathrm{app}_\i$};
  }
  \node[e1,extra] at (8.925,1.35) {$\mathrm{ack}_1$};
  \node[e2]       at (9.975,1.35) {$\mathrm{ack}_2$};
  \node[e3,extra] at (11.025,1.35) {$\mathrm{ack}_3$};
  \node[e4]       at (12.075,1.35) {$\mathrm{ack}_4$};
  \draw[map] (6.30,1.68) -- node[note,left=3pt] {regroup} (6.30,2.30);
  \node[note,anchor=east,xshift=1mm] at (12.55,1.98)
    {dashed: abstract-only acks};
  \foreach \l/\r in {0/4.15, 4.20/8.35, 8.40/12.55} {
    \draw[decorate,decoration={brace,mirror,amplitude=3pt}]
      (\l,1.00) -- (\r,1.00);
  }
  \node[row] at (-0.35,-1.90) {I/O};
  \node[ioblock] at (2.10,-1.90) {receive $b_1$};
  \node[ioblock] at (6.30,-1.90) {receive $b_2$};
  \node[ioblock] at (10.50,-1.90) {send $\mathit{ack}_2,\mathit{ack}_4$};

  \node[row] at (-0.35,-0.95) {Impl};
  \node[st] (c0) at (0,-0.95) {$C_0$};
  \node[st] (c1) at (4.20,-0.95) {$C_1$};
  \node[st] (c2) at (8.40,-0.95) {$C_2$};
  \node[st] (c3) at (12.60,-0.95) {$C_3$};
  \draw[tr] (c0) -- node[ilbl]
    {\texttt{append($e_1..e_2$)}} (c1);
  \draw[tr] (c1) -- node[ilbl]
    {\texttt{append($e_3..e_4$)}} (c2);
  \draw[tr] (c2) -- node[ilbl]
    {\texttt{flush;}\\\texttt{ack(2); ack(4)}} (c3);
  \foreach \x in {2.10,6.30,10.50} {
    \draw[map] (\x,0.85) -- (\x,0.48);
  }
  \node[relation] at (13.00,0.62) {1};
  \node[relation] at (13.00,1.98) {2};
  \node[relation] at (13.00,3.47) {3};
\end{tikzpicture}}\hspace*{0.5mm}}
\caption{Explaining an implementation execution using the ghost log.
\textit{Batches $b_1$ and $b_2$ contain $(e_1,e_2)$ and $(e_3,e_4)$.
Each log recv is a logical single-entry message. Colors identify segments.
I/O blocks show the records added by each code step.
Solid acks are actual replies, and dashed ones are abstract sends.
Close events are omitted.}}
\label{fig:interleaving-refinement}
\end{figure}
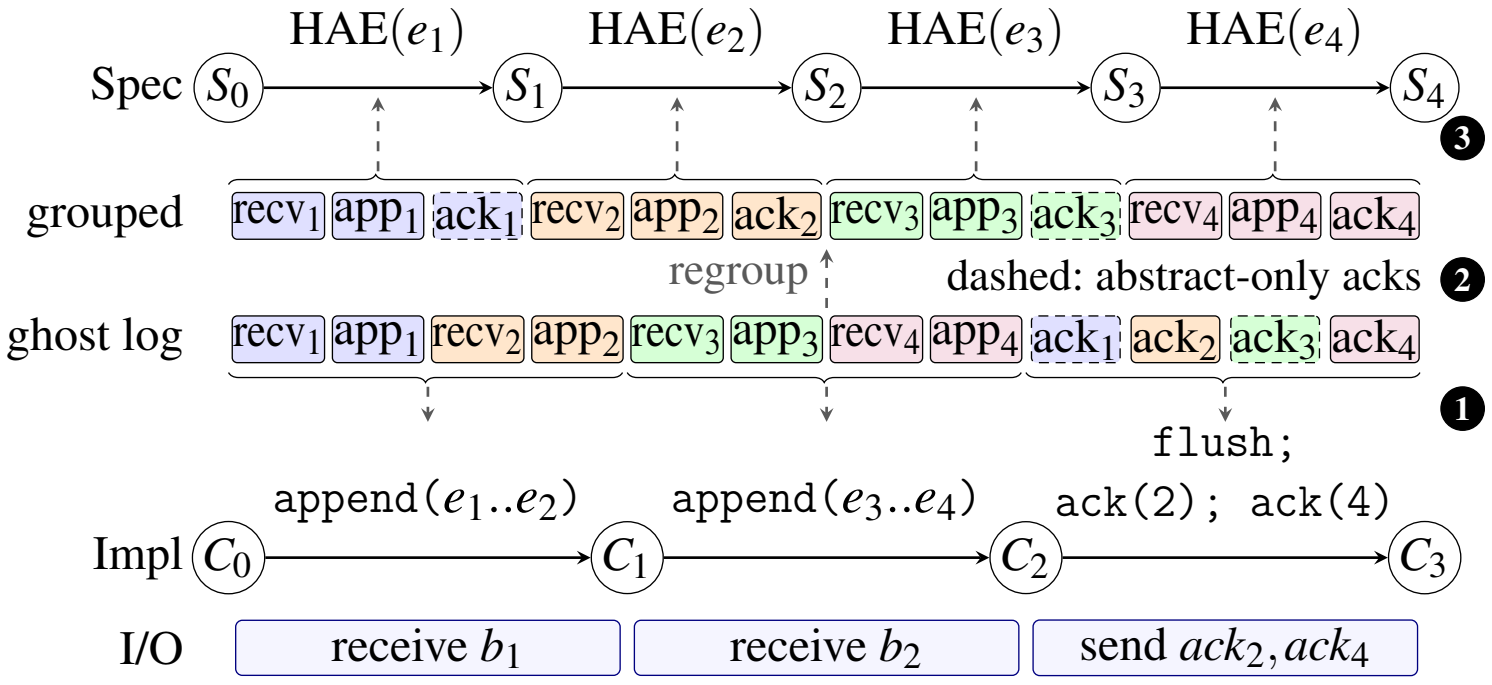

\subsection{Flexible refinement through ghost logs}
\label{sec:refinement-through-logs}
\textcolor{black}{We target \emph{flexible refinement}: for every implementation execution,
we construct a legal spec execution with the same observable behavior,
without mapping every implementation state to a spec state.}

\textcolor{black}{The key is to reason about how the implementation's effects, i.e., its state
updates and messages, can be organized into a
legal sequence of spec steps that preserves its observable behavior.}
This idea draws on transaction serializability: operations from different
transactions may interleave, yet the execution is serializable if it is
equivalent to a serial execution of those transactions.
Similarly, effects from different spec steps may interleave across
implementation calls, as long as they can be regrouped into a legal sequence of
spec steps.
Concurrent program verification uses similar reasoning to show that interleaved
executions correspond to legal sequences of atomic
operations~\cite{DaisyNFS,CCAL,CSPEC}.
This requires recording each state update and message explicitly,
independently of which code step produces it.

We introduce a \emph{ghost log} that records these effects as an
intermediate representation between the spec and the optimized code.
The log records each effect at the spec's level of abstraction:
a state update modifies the spec's abstract state, such as the sequence of
entries, rather than concrete data structures, and a batched message is
recorded as one spec message per entry.
Effects scattered across code steps can therefore be grouped by spec step
and checked directly against the corresponding spec actions.

Developers insert ghost operations alongside the code that produces these
effects. These operations exist only for verification and are erased during
compilation. Each one appends an \emph{event} to the log, recording a single
effect: state updates are recorded as \texttt{Set} events, and message sends
and receives as \texttt{Send} and \texttt{Recv} events.
Figure~\ref{fig:interleaving-refinement} shows the log for the execution in
Figure~\ref{fig:batching-mismatch}. At $C_2$, the log contains the appends for all
four entries, but their acknowledgements are recorded at $C_3$.

Because a single code step can perform parts of several spec steps,
events from different spec steps interleave in the log, so the log must also
record which spec step each event belongs to. We do so with
\emph{tickets}. A ticket identifies one spec step in progress. The code opens
a ticket with the event that triggers the spec step: a \texttt{Recv} for a
message-triggered action or a \texttt{Tick} for a spontaneous one. Later
events of that spec step are recorded under the same ticket, whether they come
from the same code step or a later one. The events recorded under a ticket form a \emph{segment},
which represents one spec step in the log; its events need not be contiguous.
In Figure~\ref{fig:interleaving-refinement}, each entry has its own ticket and
color: the segment for $e_1$ consists of $\mathit{recv}_1$, $\mathit{app}_1$,
and $\mathit{ack}_1$, with other entries' events in between, and
$\mathit{ack}_1$ is recorded by a later code step.
A segment remains \emph{open} until a \texttt{Close} event marks the spec
step's completion (omitted in Figure~\ref{fig:interleaving-refinement}).

With the log in place, refinement reduces to two proof obligations,
one connecting the log to each side: the log must match the implementation and
must conform to the spec.

\mypar{Implementation--log correspondence.}
Because developers insert the ghost operations by hand, the log is
not guaranteed to match what the code actually does: an operation could omit
an effect, record a wrong value, or log a message that was never received.
The first obligation therefore requires the log to faithfully represent the
implementation's state and communication.
For state correspondence, replaying the log's \texttt{Set} events must produce
the implementation's logical state, i.e., the view of its concrete
state. In Figure~\ref{fig:interleaving-refinement},
each $\mathit{app}_i$ is a \texttt{Set} event that updates
\texttt{entries}. Replaying these events reconstructs the implementation's
entries at the end of each code step, as illustrated by
relationship~\relationnumber{1}.

For communication correspondence, the proof compares the log with a
separate ghost structure, the \emph{I/O record} (the I/O blocks in
Figure~\ref{fig:interleaving-refinement}). Unlike the log, the I/O record is
not written by ghost operations: a wrapper placed where the code exchanges
messages with the network records the messages that pass through it, in the
implementation's own format. Correspondence requires every send in the I/O
record to have a matching \texttt{Send} event in the log, and every
\texttt{Recv} event in the log to have a matching receive in the I/O record.
Because the log records one spec message per entry, a recorded batch matches
several log events: batch $b_1$ in the I/O record matches $\mathit{recv}_1$
and $\mathit{recv}_2$. The implementation's two acknowledgements,
$\mathit{ack}_2$ and $\mathit{ack}_4$, appear in the I/O record and match
\texttt{Send} events in the log.

Neither condition requires the log and the I/O record to contain
exactly the same messages. Every \texttt{Recv} event must appear
in the I/O record, so the log cannot invent inputs. For sends, the requirement
runs the other way: the log must contain every send in the I/O record, but
may also contain \emph{abstract sends} that the code never performs. They let the log match the spec even when the
implementation sends fewer messages: in
Figure~\ref{fig:interleaving-refinement}, the log records $\mathit{ack}_1$
and $\mathit{ack}_3$ alongside the actual replies, matching the spec's
acknowledgement for each entry.

Abstract sends are safe because the spec's network may lose
messages (\S\ref{sec:tla-specs}). The spec therefore allows an execution in
which $\mathit{ack}_1$ and $\mathit{ack}_3$ are sent but lost, delivering only
$\mathit{ack}_2$ and $\mathit{ack}_4$, exactly as the implementation does.
Treating abstract sends as lost is consistent with every other node's log:
since each \texttt{Recv} event must appear in the receiver's I/O record, no
node can log the receipt of a message that was never actually sent.
The two executions thus differ in what they send but agree on what is
delivered. Since other nodes observe only delivered messages, deliveries
rather than sends are the observations to preserve, so this satisfies
\emph{observation preservation} and resolves the second challenge in
\S\ref{sec:refinement-in-practice}.

\mypar{Log--spec conformance.}
The second obligation connects the log to the spec: the log's events
must be grouped into a legal sequence of spec steps.
Grouping reorders the log so that each segment's events appear
consecutively, forming a sequence of segments, as shown by
relationship~\relationnumber{2} in Figure~\ref{fig:interleaving-refinement}.
Grouping must preserve all events, produce the same replayed state as the
original log, and preserve message dependencies.
For example, if a send precedes a receive
in the original log, it must still precede that receive after grouping.
To preserve this order, grouping allows a \texttt{Send} to move only
earlier (left) and a \texttt{Recv} only later
(right)~\cite{lipton}.
Intuitively, these moves can only widen the gap between a send and
any receive after it, so no receive ends up before a send it may depend on.
In the example, moving $\mathit{ack}_2$ next to $\mathit{app}_2$ follows this
rule without changing the replayed entry sequence or the acknowledgement's index.

After grouping, the proof certifies a segment by checking its state transition and
messages against the corresponding spec action. For example, the segment for $e_2$
contains $\mathit{recv}_2$, $\mathit{app}_2$, and $\mathit{ack}_2$.
It extends the entries from $[e_1]$ to $[e_1,e_2]$ and
acknowledges index $2$, matching \texttt{HandleAppendEntries}.
Each segment is checked from the state left by its
predecessor, so the ordered segments form a legal sequence of spec steps, as shown
by relationship~\relationnumber{3}.

\subsection{Ensuring soundness}
\label{sec:soundness}

\textcolor{black}{The two obligations are designed to establish
\emph{observation preservation} and \emph{execution legality},
the refinement requirements introduced in \S\ref{sec:state-machine-refinement}.}
For observation preservation, correspondence ties the log to the
implementation's actual behavior. It compares the log with sources that ghost
operations cannot modify, namely the implementation's concrete state and the
I/O record, so an omitted, wrong, or fabricated event causes verification to
fail. The argument trusts only that the I/O record captures the messages that
actually cross the network and that their contents are interpreted
correctly, the one link between the verified code and the outside world; \S\ref{sec:library-audit} describes how reviewers audit it.
For execution legality, conformance ensures that each node's grouped
segments form a legal sequence of spec steps. This alone does not yet establish
refinement, for two reasons. First, it yields a separate sequence for each node, whereas
refinement requires a single legal execution of the distributed spec, in which
a step that receives a message comes after the step that sent it. Second,
conformance checks only closed segments, so a message already sent by a
segment that is still open may never be checked against the spec. We close
each gap below.

\mypar{From nodes to distributed executions.}
\label{sec:composition}
Both obligations are checked on each node's own log, but refinement
is defined against the distributed spec, whose executions interleave
the steps of all nodes over a shared network (\S\ref{sec:tla-specs}).
The proof therefore connects the nodes' closed segment sequences through
the causal order of message exchanges, placing the sending segment of each
message before its receiving segment.
This is possible because grouping preserves the local order needed to make
these connections. For example, if node A sends a request, B receives it and
replies, and A receives the reply, grouping keeps A's request-sending segment
before its reply-receiving segment.
These constraints yield a serial schedule that respects both each node's
segment order and message dependencies.
In this schedule, each segment's triggering message has already been produced
when the segment executes, and segments from other nodes change only their own
nodes' states and the network.
Each segment therefore executes as a legal step of the
distributed spec.
Appendix~\ref{sec:composition-theorem} states this result formally.

\mypar{Covering open segments.}
The two obligations establish refinement only if
their checks cover the same observable behavior, i.e.,
no observation captured by correspondence may escape the conformance check.
The difficulty is that correspondence checks all effects already recorded,
but if conformance examines only closed segments,
behaviors from open segments may remain unchecked.

For example, an implementation may send a message and record it in the log.
If the developer forgets to insert
a \texttt{Close} event, the segment is never closed and
the conformance check never examines it.
Both correspondence and conformance checks can pass even if the message is invalid and other nodes
have already acted on it.
Therefore, the proof cannot simply assume that every segment will eventually close.

To close this gap, we impose a closing discipline: at the end of
each step, every \texttt{Send} event in the log must belong to a
closed segment, i.e.,
any segment that sends a message must close before the sending step ends.
We require every step to terminate, ensuring
that any execution reaches the end of a step, where this discipline and
both obligations are checked.

This discipline comes at a cost. A spec step may still be carried
out across several code steps, but the code step that sends its message must
also complete it. Implementations that send a message and defer other effects
of the same spec step, such as state updates, to a later code step must be
restructured before our method applies. We did not encounter this pattern in
our six case studies.

\textcolor{black}{
Together, these requirements complete our refinement argument.
Correspondence connects every actual send to a log event, the closing
discipline places that event in a closed segment, and conformance and
composition ensure that these segments form a legal distributed spec execution
from the initial state.
Maintaining these requirements throughout execution establishes
\emph{observation preservation} and \emph{execution legality} from
\S\ref{sec:state-machine-refinement}, and thus flexible refinement.
Every implementation execution has a legal spec execution with
the same observable behavior, and all exposed observations are
accounted for by completed actions in that spec execution.}

\mypar{Guarantees.} 
When we prove that an implementation 
satisfies \sys{}'s obligations, it enjoys the following guarantees.

  \emph{Observable behavior.} Every implementation execution has a
  legal spec execution with the same observable behavior. The implementation
  therefore satisfies every safety property of the spec that is stated over
  observable behavior. 

  \emph{State.} If, at the end of every code step, each open segment
  contains either all of the state updates of its spec step or none of them,
  then the implementation's logical state at the end of every code step is a
  state the spec can reach, and therefore satisfies every invariant of the
  spec. This is the guarantee of a classical refinement mapping.

An implementation that leaves an open segment with only some of its state
updates keeps the first guarantee, but its logical state need not be reachable
in the spec. For example, a follower that advances its commit index in one code
step and stores the entry in the next would, in between, claim to have
committed an entry it does not hold.

All six of our case studies meet the condition of the second guarantee. In five
of them, no segment is open at the end of a code step. In OpenRaft, segments
stay open across code steps, but only their messages are pending.

\providecommand{\groupvalid}{\ifmmode\mathrm{GroupValid}\else\texttt{GroupValid}\fi}

\begin{figure}[!t]
\centering
\makebox[\columnwidth][c]{\begin{minipage}{1.05\columnwidth}
\input{Figure/instrumented-service-lifecycle}
\end{minipage}}
\caption{The instrumented implementation of the running example, with
implementation code in black, ghost state updates in blue, and proofs and
contracts in purple. The code and contract template are schematic.}
\label{fig:instrumented-service}
\end{figure}

\section{Realizing Ghost-Log Refinement}\label{sec:verification-framework}

The obligations of ghost-log refinement concern entire executions, yet Verus
verifies code one function at a time. \sys bridges this gap with a reusable
framework that expresses the obligations as contracts on individual code steps
and composes their proofs into refinement of the distributed system.
The framework maintains ghost state alongside the
implementation (\S\ref{sec:ghost-log-structure}), defines the contracts
(\S\ref{sec:verification-contracts}), and provides lemmas for establishing
them (\S\ref{sec:establishing-contracts}). It also supports concurrent code
(\S\ref{sec:concurrency-support}) and limits what reviewers must audit
(\S\ref{sec:library-audit}).

\subsection{Maintaining ghost state}\label{sec:ghost-log-structure}
Alongside the implementation state, \sys maintains three pieces of ghost state
(Figure~\ref{fig:instrumented-service}): a log (\texttt{self.log}),
I/O records (\texttt{self.io}), and a ticket map (\texttt{self.tickets}).

\mypar{Log and tickets.}
Developers maintain the log and tickets through framework interfaces that
open tickets, record events, and close segments.
In Figure~\ref{fig:instrumented-service}, for each received entry,
\texttt{handle\_append\_entries} opens a ticket and records the triggering
receive event (lines~13--15).
Only the ticket-opening operation can record a \texttt{Recv} or \texttt{Tick},
so a segment's receive always precedes its sends.
The ticket's permission specifies the events allowed by the spec action.
Here, these are a state update and an
acknowledgement for the received entry (lines~9--11).
After the ticket is opened, each concrete append (line~16) is followed
by a call to \texttt{record}, which appends the corresponding \texttt{Set}
event under the ticket ID (lines~17--18).

The second half of the \texttt{AppendEntries} action runs in
\texttt{flush\_and\_ack}. After persistence, the code sends acknowledgements for each batch (line~28)
and records a \texttt{Send} event for each entry
in the batch (lines~31--32).
The final acknowledgement for each batch matches the actual reply;
the others are abstract sends, as explained in \S\ref{sec:refinement-through-logs}.
After sending acknowledgements, the proof calls
\texttt{close\_append} to close the segment and validate its legality (line~33).

\mypar{I/O records.}
The I/O wrapper encapsulates the network interface and captures I/O records
automatically: its contracts add each message actually sent or received to
\texttt{self.io}. The code calls the network through the wrapper wherever it
exchanges messages (Figure~\ref{fig:instrumented-service}, line~28).

\begin{figure}[!t]
\centering
\input{Figure/framework-template}
\caption{Common verification contracts.
The record interface and macro definitions are schematic.
}
\label{fig:framework-template}
\end{figure}

\subsection{Verification contracts}\label{sec:verification-contracts}
\label{sec:log-obligations}
We use common contracts to enforce the proof obligations and disciplines
discussed in \S\ref{sec:ghost-log-refinement}.

\mypar{Interface contracts.}
The framework provides common interfaces with contracts for ghost-state updates.
Opening a ticket requires a permission containing only events
allowed by the corresponding spec action.
The \texttt{record} interface then requires
each event added to the log to match that permission
(Figure~\ref{fig:framework-template}(a)).
These checks prevent a developer
from inserting arbitrary events into the log.
\sys encapsulates ghost state in tracked handles with private fields,
so updates must go through the framework’s interfaces.

\mypar{Code-step contract.}
A \emph{code step} is a segment of implementation execution;
in the running example, each function call is a code step.
\texttt{StepInv} combines implementation--log correspondence,
log--spec conformance, and the closing discipline from
\S\ref{sec:ghost-log-refinement} (Figure~\ref{fig:framework-template}(b)).
The proof establishes \texttt{StepInv} initially and preserves it across
code steps, which may only append to the log
(Figure~\ref{fig:framework-template}(c)).
Each code step must also terminate so that these checks cannot be
postponed indefinitely.

For \emph{implementation--log correspondence}, $\statematch$ requires
replaying the log's \texttt{Set} events to reconstruct
the implementation's state view.
$\iomatch$ requires every sent message in \texttt{self.io} to have a matching
\texttt{Send} in the log, and every logged \texttt{Recv} to match a received
message in \texttt{self.io}.

For \emph{log--spec conformance}, $\groupvalid$ requires that grouping
events into contiguous segments preserve the original log's behavior.
$\loglegal$ requires the grouped closed segments to form a legal
sequence of spec steps from the initial state.
To enforce the closing discipline, $\sendsclosed$ requires each logged
\texttt{Send} to have a later \texttt{Close} in the same segment.

\mypar{Closing contract.}
To close a segment, the code calls an action-specific lemma
(Figure~\ref{fig:instrumented-service}, line~33).
The lemma proves that the segment legally extends the preceding closed
segments, then appends \texttt{Close} and marks the ticket closed while
preserving \texttt{Conformance}
(Figure~\ref{fig:framework-template}(d)).

These contracts are defined as macros that developers attach
to their functions and close lemmas (Figure~\ref{fig:instrumented-service},
lines~1, 23, and~38), so that Verus checks these functions against
the same proof obligations across implementations.

\subsection{Establishing the contracts}\label{sec:establishing-contracts}
We show how to prove the contracts in the running example.

\mypar{Code-step proof.}
For each code step, the main task is to establish $\statematch$ and
$\iomatch$. In both functions in Figure~\ref{fig:instrumented-service},
the log records received entries, appends, and acknowledgement sends.
The proof checks that replaying \texttt{Set} events reconstructs
\texttt{self.entries}, recorded receives match incoming entries, and each
actual acknowledgement matches a recorded send, establishing
implementation--log correspondence at each function boundary.

\mypar{Closing proof.}
A function that closes a segment also needs a closing proof of $\groupvalid$
and $\loglegal$, showing that the segment legally extends the spec execution.
This requires two checks: grouping its events without changing the log's
behavior, and validating its transition against the spec action.

\mypar{Event grouping.}
The proof gathers the newly closed segment's events after
the previously closed segments, followed by the remaining open segments'
events. Suppose $A$ is already closed, $B$ is being closed, and $c_1$
belongs to an open segment. Closing $B$ produces the log
$H' = H + [\mathrm{Close}_B]$ and a ticket map $\mathit{tickets}'$ with
$B$ marked closed. Let $G = \mathit{group}(H',\mathit{tickets}')$.
For example:
\begin{equation*}
\begin{aligned}
H' &= [a_1,b_1,c_1,a_2,\mathrm{Close}_A,b_2,\mathrm{Close}_B],\\
G &= [a_1,a_2,\mathrm{Close}_A,b_1,b_2,\mathrm{Close}_B,c_1].
\end{aligned}
\end{equation*}

This places $B$ after $A$ while retaining $c_1$ in the log.
The proof must show that reordering retains each event occurrence exactly
once and preserves the replayed state and send-before-receive dependencies.
Write $\mathrm{replay}(s,H)$ for applying $H$'s \texttt{Set} events from
state $s$, and let $s_0$ be the initial spec state.
The conditions are:
\begin{equation*}
\begin{aligned}
  &\mathrm{GroupValid}(H',\mathit{tickets}') \triangleq \\
  &\quad \mathrm{replay}(s_0,H') = \mathrm{replay}(s_0,G)
    \;\land\; (\forall\,e.\; e \in H' \leftrightarrow e \in G)\\
  &\quad \land\; \forall\,s \in H'.\mathrm{send},\ r \in H'.\mathrm{recv}.\;
    s <_{H'} r \Longrightarrow s <_G r.
\end{aligned}
\end{equation*}

Here $H'.\mathrm{send}$ and $H'.\mathrm{recv}$ denote send and receive
event occurrences, and $s <_X r$ means that $s$ precedes $r$ in $X$.
Preserving this local order lets the composition proof connect the nodes'
segment sequences into a legal distributed spec execution
(\S\ref{sec:composition}, Appendix~\ref{sec:composition-theorem}).

\begin{figure}[t]
\centering
\makebox[\columnwidth][c]{\resizebox{1.1\columnwidth}{!}{\begin{tikzpicture}[
  >=stealth, font=\small, yscale=0.85,
  row/.style={anchor=east,font=\large},
  state/.style={circle,draw,inner sep=1pt,minimum size=15pt,font=\large},
  event/.style={draw,rounded corners=1.5pt,inner sep=1pt,
               minimum height=14pt,font=\large},
  a/.style={event,fill=blue!12},
  b/.style={event,fill=orange!20},
  map/.style={->,dashed,thick,black!65},
  lab/.style={font=\large,inner sep=1pt}
]
  \node[row] at (-0.3,5.0) {spec};
  \node[state] (s0) at (0.15,5.0) {$s_0$};
  \node[state] (s1) at (5.0,5.0) {$s_1$};
  \node[state] (s2) at (9.85,5.0) {$s_2$};
  \draw[->,thick] (s0) -- node[lab,above] {$\mathrm{Update}(1)$} (s1);
  \draw[->,thick] (s1) -- node[lab,above] {$\mathrm{Update}(2)$} (s2);

  \node[row] at (-0.3,3.75) {grouped};
  \node[a] at (0.9,3.75) {$\mathrm{update}_1$};
  \node[a] at (2.4,3.75) {$\mathrm{ack}_1$};
  \node[a] at (3.9,3.75) {$\mathrm{Close}_1$};
  \node[b] at (5.85,3.75) {$\mathrm{update}_2$};
  \node[b] at (7.35,3.75) {$\mathrm{ack}_2$};
  \node[b] at (8.85,3.75) {$\mathrm{Close}_2$};
  \draw[decorate,decoration={brace,amplitude=3pt}] (0.25,4.06) -- (4.55,4.06);
  \draw[decorate,decoration={brace,amplitude=3pt}] (5.2,4.06) -- (9.5,4.06);
  \draw[map] (2.4,4.23) -- (2.4,4.78);
  \draw[map] (7.35,4.23) -- (7.35,4.78);

  \node[row] at (-0.3,2.55) {ghost log};
  \node[a] at (0.9,2.55) {$\mathrm{update}_1$};
  \node[b] at (2.4,2.55) {$\mathrm{update}_2$};
  \node[a] at (3.9,2.55) {$\mathrm{ack}_1$};
  \node[a] at (5.4,2.55) {$\mathrm{Close}_1$};
  \node[b] at (6.9,2.55) {$\mathrm{ack}_2$};
  \node[b] at (8.4,2.55) {$\mathrm{Close}_2$};
  \draw[map] (4.9,2.88) -- node[lab,right] {regroup} (4.9,3.45);

  \node[row] at (-0.3,1.25) {thread A};
  \draw[->,thick] (0,1.25) -- (9.85,1.25);
  \node[a] at (0.8,1.25) {lock 1};
  \node[a] at (2.2,1.25) {update 1};
  \node[a] at (6.5,1.25) {ack 1};
  \node[a] at (8.2,1.25) {unlock 1};

  \node[row] at (-0.3,0.05) {thread B};
  \draw[->,thick] (0,0.05) -- (9.85,0.05);
  \node[b] at (3.0,0.05) {lock 2};
  \node[b] at (4.4,0.05) {update 2};
  \node[b] at (7.5,0.05) {ack 2};
  \node[b] at (9.2,0.05) {unlock 2};
  \draw[densely dotted] (5.65,-0.30) -- (5.65,1.60);
  \node[lab,below] at (5.65,-0.30) {persist both};
\end{tikzpicture}}}
\caption{Two concurrent row operations and their shared ghost log.
Colors identify each operation's events.
}
\label{fig:concurrent-row-history}
\end{figure}
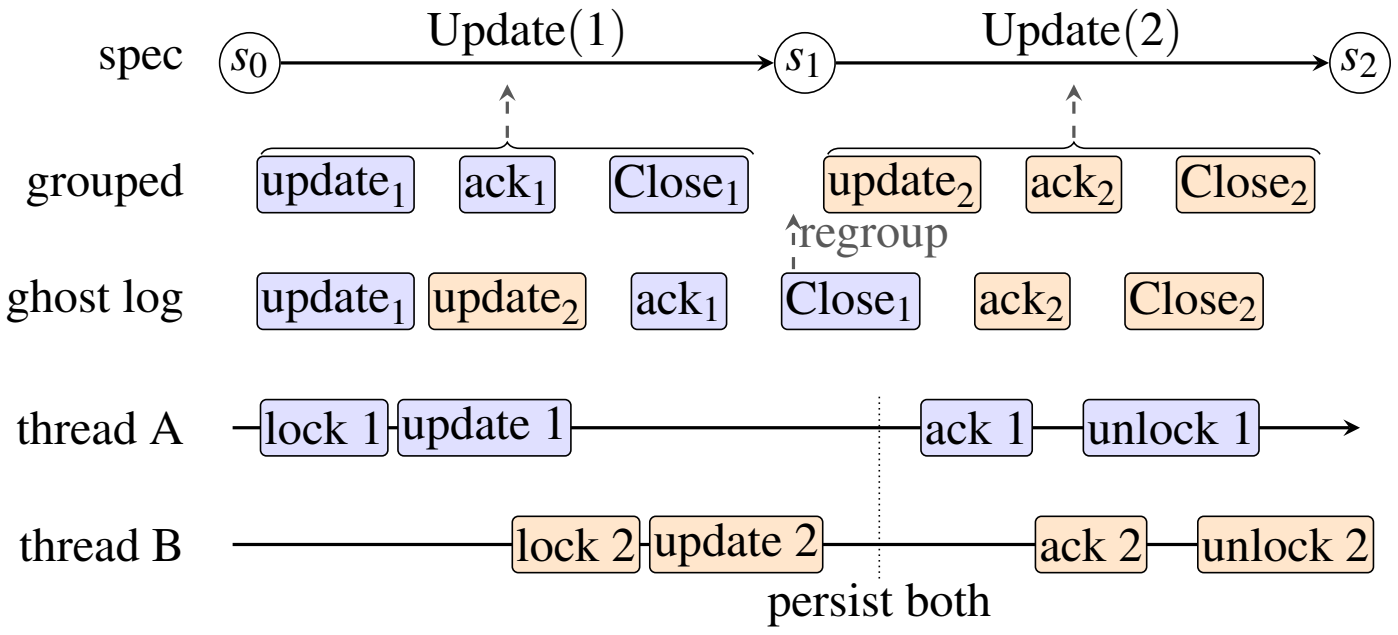

\noindent\emph{Action checking.}
$\loglegal$ requires the grouped closed segments to form a
legal spec execution. For these segments $[g_1,\ldots,g_n]$, let $A_i$
be the spec action retained in $g_i$'s ticket, $M_i$ its input and output messages, and
$s_i = \mathrm{replay}(s_{i-1},g_i)$. Then
\begin{equation*}
  \loglegal(H',\mathit{tickets}') \triangleq
  \forall\,1\leq i\leq n.\; A_i(s_{i-1},s_i,M_i).
\end{equation*}

Closing a segment thus checks that the state left by the preceding segments
satisfies the next action's precondition and that the new segment's events
produce the required state transition and messages.
For example, to close the segment for an append at index $k$,
\texttt{close\_append}
(Figure~\ref{fig:instrumented-service}, line~33) first checks that the
preceding segments leave $k-1$ entries, denoted by $E$.
It then checks that the new segment receives entry $e$, records
$\texttt{Set}(E + [e])$, and sends $\texttt{ack}(k)$.
These effects constitute a legal \texttt{HandleAppendEntries} step from $E$,
extending the entries to length $k$ and acknowledging that index.
Closing this segment therefore preserves $\loglegal$.

The proofs of $\statematch$, $\iomatch$, and $\groupvalid$ depend on the
implementation: they relate the code's concrete state and communication
to the log and justify grouping its effects.
Lemmas connecting the grouped log to spec actions depend
only on the spec's action logic, so they can be reused across implementations
of the same spec.

\subsection{Concurrency support}\label{sec:concurrency-support}

\sys extends the code-step contracts to concurrent code whose shared
state is protected by mutexes, read-write locks, or latches.
Consider a table example with one lock
per row. As shown in Figure~\ref{fig:concurrent-row-history},
each \texttt{Update} action updates a row and sends an
acknowledgement after persistence. Thread A holds row 1's lock while
thread B holds row 2's lock, allowing both rows to be updated concurrently.
How can A establish \texttt{StepInv} while B is halfway through updating row 2?

The key is to reason locally about each thread's protected state.
The concurrent version of \texttt{StepInv} therefore uses a local $\statematch$:
thread A compares row 1 with its value reconstructed from the ghost log, while
B does the same for row 2. Neither must establish correspondence for the whole table.
Building on Rust's ownership model and
Verus's concurrency support~\cite{verus}, the proof associates each row's
lock with exclusive access to the row and its local $\statematch$ guarantee.
Thread A acquires this guarantee with the lock, updates row 1 and records
$\mathrm{update}_1$, then restores the guarantee before unlocking.
The next holder therefore starts with the row's state correspondence
already established.

However, the row lock does not protect the rest of \texttt{StepInv}.
After persistence, thread A sends $\mathrm{ack}_1$ while still holding row 1's
lock. If A adds this message to the I/O records before recording the
corresponding \texttt{Send} in the log, $\iomatch$ is temporarily violated.
B cannot rely on $\iomatch$ to establish \texttt{StepInv} during this interval.
We therefore maintain $\iomatch$, $\groupvalid$, $\loglegal$, and
$\sendsclosed$ in a shared atomic invariant. Each thread that wants to update the ghost state
must open the invariant, update ghost
state, and restore the predicates before closing it, all within one atomic
block. A thread that records a \texttt{Send} must close
its segment before closing the atomic invariant. This prevents other threads from observing the intermediate
inconsistent ghost state.

Each thread can therefore establish its code-step contracts independently.
At lock acquisition and release, its local $\statematch$ and the shared
predicates maintained by the atomic invariant establish the concurrent
\texttt{StepInv}. The local $\statematch$ guarantees across all rows
establish state correspondence for the entire table.

In Figure~\ref{fig:concurrent-row-history}, each thread records and sends its
acknowledgement inside the atomic invariant, then calls a closing lemma that
groups the update with its acknowledgement, proves an \texttt{Update} step,
and records \texttt{Close}, restoring $\sendsclosed$. Since the updates affect
different rows, this grouping preserves the table state. The thread then
closes the invariant and releases its row lock with \texttt{StepInv}
established.

\vspace{-3pt}
\subsection{Auditing refinement proofs}\label{sec:library-audit}

Since AI agents may write most of the instrumentation and proofs, developers
need a clear answer to what they must still check themselves. Reviewing the
proofs is impractical, as they often run to tens of thousands of lines, and
also unnecessary, since Verus checks every proof against its contract.
Developers instead audit what Verus cannot check: whether the verified model
is connected to the real system. As in any verification effort, the spec
itself is trusted.

Concretely, developers audit two things for each system. First, the I/O
boundary: the I/O wrapper must sit where messages actually cross the network,
and the message views must correctly interpret their contents. This is the
only link between real I/O and the model. A fake view that reads messages
from the ghost log, for example, would make $\iomatch$ trivially true while
actual messages remain unchecked. Second, the external contracts, i.e.,
assumptions the verified component makes about surrounding code, must hold in
real deployments.

Developers need not audit anything else. \sys's common definitions
(Appendix~\ref{sec:common-library}), namely the contracts, ghost-state
interfaces, and the statement of the composition theorem, are shared by all
systems and audited once as part of \sys. The contracts reduce every other
link to checks that Verus performs: $\iomatch$ ties logical messages to the
log, $\sendsclosed$ places every recorded send in a closed segment, the
closing contract preserves log--spec conformance, and the composition theorem
connects the node logs to a legal distributed spec execution. The interfaces
protect ghost state, so neither instrumentation nor proofs can bypass these
contracts.

Appendix~\ref{sec:human-auditing} details the audit steps for raft-rs as an
example. In practice, we found auditing essential: it uncovered mistakes in
how our proofs were connected to the real systems, one of which had hidden a
bug (\S\ref{sec:ai-auditing}).

\begin{table*}[t]
\centering
\small
\captionsetup{position=bottom,skip=3pt}
\setlength{\tabcolsep}{2pt}
\begin{tabular*}{\textwidth}{@{\extracolsep{\fill}}lllccccccccccc@{}}
\toprule
\multirow{2}{*}{System} & \multirow{2}{*}{Component}
& \multirow{2}{*}{Domain} & \multirow{2}{*}{\shortstack{Original\\Spec}}
& \multirow{2}{*}{\shortstack{GitHub\\Stars}}
& \multirow{2}{*}{Verbatim} & \multicolumn{5}{c}{LoC}
& \multirow{2}{*}{\shortstack{External\\Contracts}} & \multicolumn{2}{c}{Bugs} \\
\cmidrule(lr){7-11} \cmidrule(lr){13-14}
& & & & & & Spec & Impl & Proof & Trusted & Audit & & Total & New \\
\midrule
\href{https://github.com/tikv/raft-rs}{raft-rs} & Raft core & Consensus & TLA$^{+}$ & 3.4k & 87.8\% & 1,318 & 6,563 & 21,041 & 270 & 242 & 14 & 8 & 3 \\
\href{https://github.com/databendlabs/openraft}{OpenRaft} & Raft core & Consensus & TLA$^{+}$ & 2.1k & 86.1\% & 1,635 & 10,435 & 24,199 & 238 & 136 & 13 & 5 & 3 \\
\href{https://github.com/tikv/tikv}{TiKV} & Transaction layer & Transactions & Percolator model & 17.0k & 90.2\% & 1,113 & 8,182 & 46,452 & 622 & 211 & 12 & 5 & 2 \\
\href{https://github.com/smoltcp-rs/smoltcp}{smoltcp} & TCP & Networking & RFC 9293 & 4.7k & 93.4\% & 300 & 3,342 & 5,267 & 119 & 114 & 8 & 14 & 11 \\
\href{https://github.com/libp2p/rust-libp2p}{libp2p} & Kademlia & P2P & Paper, docs & 5.7k & 88.7\% & 850 & 4,746 & 13,902 & 385 & 173 & 9 & 15 & 14 \\
\href{https://github.com/TimelyDataflow/timely-dataflow}{Timely} & Progress tracking & Dataflow & Isabelle & 3.7k & 86.9\% & 1,136 & 2,692 & 10,271 & 200 & 52 & 8 & 1 & 1 \\
\bottomrule
\end{tabular*}
\caption{Overview of our verification efforts on six real-world systems.
Verbatim is the percentage of the original code preserved in the ported version.
Implementation and proof LoC cover the verified components.
Trusted LoC counts unverified functions and trusted external APIs.
Audit LoC counts message view functions and I/O wrapper contracts. External contracts are requirements that
code outside the verified components must satisfy for the components'
correctness guarantees to hold.}
\vspace{-5mm}
\label{tab:case-study-overview}
\end{table*}

\vspace{-3pt}
\section{Verifying Real-World Systems}
\label{sec:real-world-systems}

We have applied \sys to six widely used, real-world systems, spanning consensus, transactions, networking, peer-to-peer
systems, and dataflow (Table~\ref{tab:case-study-overview}).
These systems differ substantially in their
protocols, implementations, and optimizations, allowing us
to study how \sys applies across diverse real-world systems.
Moreover, the studied systems are important building blocks for many production applications.
For example,
raft-rs and TiKV support TiDB~\cite{raft-rs,tikv},
OpenRaft provides consensus for systems including Databend~\cite{databend-meta},
CnosDB~\cite{cnosdb-releases}, and Hiqlite~\cite{hiqlite-architecture}, and
approximately 4,800 public GitHub repositories depend on
smoltcp~\cite{smoltcp-dependents}.
We verify 35,960 lines of Rust code across these systems.
The proofs comprise 121,132 lines;
message view functions and I/O wrapper contracts, which require expert
auditing, span 52--242 lines per system.
Verification uncovered 48 bugs, including 34 unknown ones.

\para{Trusted base.}
Not all code used by the port is verified.
Besides the verifier, compiler, and OS, the verification trusts two kinds of
code. \emph{Trusted external APIs} are operations the verified code calls but
that lie outside the port: library operations for which we supply trusted
contracts (e.g., \texttt{BinaryHeap} operations)
and components of the system we did
not port (e.g., TiKV's concurrency manager, a lock-free component built on
\texttt{unsafe} code). \emph{Unverified functions} are functions within the
port whose bodies are not verified. These include I/O wrappers whose contracts
capture the messages sent and received by the code, while their bodies perform
the actual I/O and remain unverified.
Table~\ref{tab:case-study-overview} reports their size.

\subsection{Verification Scope and Specs}

Existing system modularity generally allowed us
    to isolate a component for verification
    and treat its interactions with the rest of
    the system as {\it external contracts}.
We use \sys to verify the core components of the target systems,
    as shown in Table~\ref{tab:case-study-overview}.
Specifically, raft-rs, OpenRaft, and smoltcp implement the Sans I/O pattern~\cite{sans-io,firezone-sans-io}, where the core logic does not perform I/O but delegates it to external components.
For TiKV's transaction layer, Kademlia's core, and Timely's progress tracker, we apply the same principle and use existing module structures as the boundaries during the verification.

\para{Specifications.}
When an existing TLA-style formal spec is available, we port it to Verus and extend it as needed. For raft-rs and OpenRaft, we extend Ongaro's TLA$^{+}$ spec~\cite{raft-tla} to cover ReadIndex and membership changes.
When no TLA-style spec is available, we derive the spec from other existing formal models when possible.
Timely's spec draws on an Isabelle model~\cite{timely-progress-isabelle}, while TiKV extends an earlier transaction model based on Percolator~\cite{percolator}.
When no formal model exists, we construct the spec from protocol standards, technical papers, and documents.
Our smoltcp spec is based on the TCP RFC~\cite{rfc9293}, while our Kademlia spec draws on the protocol paper and libp2p documentation~\cite{kademlia,libp2p-kad-spec}.
For all the Verus specs, we proved the target safety properties of the specs.

\subsection{Verification Process}

Using \sys to verify the six systems involves three recurring tasks: (1) porting the target components to the subset of Rust supported by Verus while preserving their behavior, (2) verification exposing implementation bugs that must be fixed before the proof can proceed, and (3) constructing the refinement proofs. We discuss our experience with each task.

\subsubsection{Porting code to Verus}
\textcolor{black}{Verus supports a subset of Rust's language features~\cite{verus,verus-sosp},
so porting the selected components requires changing the original code.
Table~\ref{tab:porting-changes} in Appendix~\ref{sec:porting-changes} lists the
changes.}

\textcolor{black}{Most changes do not affect the code's behavior. They rewrite constructs that
Verus rejects or cannot reason about into equivalent ones. For example, we replace
iterator chains with explicit loops that perform the same operations in
the same order, give names to return values so that contracts can refer to them,
and split long functions into multiple helpers to make their proofs more manageable.}

\textcolor{black}{A few changes may affect the code's behavior or performance. First, data structures that rely
on unsafe code, such as Timely's \texttt{SmallVec}, are replaced by safe
implementations that we verify to have the same functionality and interfaces.
Second, invalid inputs that the original only warns about are rejected,
because the proof holds only for valid inputs.}

Across the six cases, 86.1\%--93.4\% of the selected original code remains
unchanged.
We use differential testing to detect unintended behavioral changes, but
correctness does not depend on exact equivalence to the original code.
Verification establishes that the ported version satisfies its spec as the correctness criterion.
The ported version thus provides verified
replacements that preserve the original interfaces
and performance characteristics (see \S\ref{sec:perf}).

\subsubsection{Fixing bugs}

Verification does not always proceed directly to a completed proof. When a proof obligation fails, we determine whether the failure reflects an incomplete proof or an execution of the implementation that violates the spec. For the latter, we correct the implementation and continue verification. This process repeats as verification reaches new code paths and establishes additional obligations.

A failed proof exposes an execution that violates the spec. For example, OpenRaft could commit an overwritten log entry (OR-01), TiKV could lose an update because of an incorrect commit timestamp (TX-02), smoltcp could corrupt a byte stream through an interaction between retransmission and keep-alive (TCP-09), and Kademlia could unnecessarily stall a lookup until timeout (KAD-09).
Table~\ref{tab:bug-findings} lists the bugs found in the original systems during the verification process; they are corrected in the verified systems.

The verification process also makes external contracts explicit---what the verified component requires from its dependencies such as its host, storage, network, and clients.
External contracts specify the conditions that the surrounding system must guarantee for the verified component's correctness to hold.
For example, raft-rs delegates persistence and message transmission to its embedding application such as TiKV. Its correctness depends on how the application performs these operations. Before sending a message, the application must persist the relevant state so that it cannot be lost in a crash after other nodes have acted on the message. The application must also not compact log entries beyond the applied index, which could discard operations before they are applied to application state.

Given external contracts, we check whether the dependent systems satisfy these contracts using AI tools and fix violations if any.
Checking external contracts uncovered six bugs, as listed in Table~\ref{tab:external-bug-findings}.
For example, raft-rs requires votes to be persisted before they can be forgotten across a restart, but an uninitialized peer could vote without persistence and vote again after restarting (R-09). TiKV requires the GC safe point to remain below the start timestamp of active transactions, but TiDB could lose an active transaction's GC registration and allow a conflicting delete record to be collected (TX-04).

\subsubsection{Proof  effort}

The proof effort depends strongly on how spec actions map onto code steps. Combining multiple spec actions in one code step is relatively straightforward---the proof separates their effects into segments and checks each against its corresponding spec action.
For example, a single packet-processing call in smoltcp can realize three spec actions, while batching in raft-rs and Timely combines multiple actions in one call. More effort is required when a single spec action spans multiple code steps, because other operations may interleave before it completes. OpenRaft, for example, processes other requests while waiting for a flush before replying, requiring the proof to account for these intermediate interleavings.

Concurrency adds another source of proof effort. In TiKV, workers hold latches on a transaction's keys while reading snapshots and preparing updates. Verifying this code requires connecting latch ownership to exclusive permissions, ensuring that other threads cannot invalidate state on which an operation relies. This ownership and synchronization reasoning contributes to TiKV's proof-to-implementation LoC ratio of 5.68:1, the highest among the six systems (Table~\ref{tab:case-study-overview}).

\subsection{AI assistance and human auditing}\label{sec:ai-auditing}

\textcolor{black}{Our framework expresses clear proof obligations as common contracts,
giving coding agents concrete tasks. We used coding agents
(Claude Code with Opus 5.5 and Fable 5.1/5.2) throughout the verification
process, including porting code, instrumenting the code, applying
contracts, and proving that individual code steps satisfy them.
When an obligation could not be discharged, the agents
reported potential bugs. Human review confirmed
the bugs reported in Table~\ref{tab:bug-findings}; the agents then
fixed them and continued verification.}

\textcolor{black}{
For our six cases, one person verified all using a single individual Claude Ultra
subscription. From porting the code to completing the refinement proof,
verification took 8 hours for smoltcp, 13 for Timely, 19 for raft-rs,
20 for Kademlia, 29 for OpenRaft, and 42 for TiKV.}

\textcolor{black}{Verus mechanically checks the resulting instrumentation and proofs.
The human role was therefore to define the verification scope, review bug
findings, and audit whether the proofs capture real system behavior:
(1) message views correctly interpret actual I/O captured at the right
boundaries, and (2) external contracts reflect the component's actual uses.}

\begin{figure}[t]
\centering
\includegraphics[width=\columnwidth]{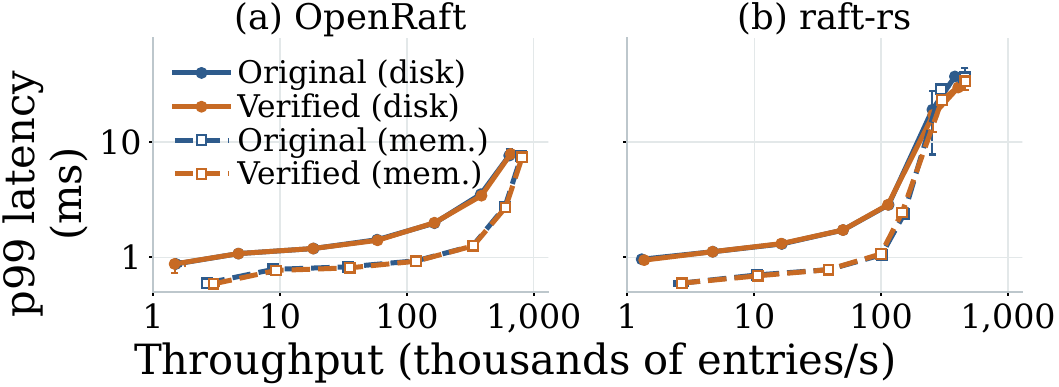}
\caption{Throughput and p99 write latency for OpenRaft and raft-rs. Error bars show 95\% bootstrap confidence
intervals.}
\label{fig:openraft-performance}
\end{figure}

Choosing the wrong I/O boundary can leave bugs outside verification. In OpenRaft, the Raft engine tells an external replication stream which log entries to replicate. The stream later reads those entries and a commit index to construct an AppendEntries message. Our initial proof constructed expected messages from the engine's requests and established $\iomatch$ for them, assuming that the stream would produce matching messages. This left the actual message-construction code outside verification. Bringing that code into the verification boundary exposed a bug: the stream could combine entries from an old term with a commit position from a newer term, causing other replicas to apply a stale entry. Thus, auditing must ensure that the observable behavior reasoned about by the proof comes from the code that actually produces it.

We also find that a valid refinement proof can still rely on external contracts that are too restrictive for real deployments. Our initial raft-rs contract required the host to persist state before sending any messages. TiKV, however, uses an optimization that allows leaders to send some messages before persistence, violating this contract. We therefore relaxed the contract and extended the proof to cover these early sends. This experience shows that external contracts must be audited against how the component is actually used, rather than accepted merely because they make the proof succeed.

\if
While Verus checks the generated instrumentation
and proofs against the contracts,
we checked that the proof was connected to actual I/O
through the message view functions and correct I/O recording boundaries.

Choosing the wrong I/O boundary can leave bugs hidden.
In OpenRaft, the Raft engine issues
requests telling an external
replication stream which log entries to replicate.
The stream later reads those
entries and a commit index to construct an AppendEntries message.
Our initial proof constructed expected messages from the engine's requests and
established $\iomatch$ for those messages, assuming that the stream would
produce matching messages.
This left the message-construction code outside
verification. Bringing that code into verification exposed a bug: the stream
could combine entries from an old term with a commit position from a newer term,
causing other replicas to apply a stale entry.
The lesson is that the source of real observable behavior matters.
The auditing process must ensure that the observable behavior checked by proofs is from the correct sources.

Even when refinement holds, overly restrictive external contracts can
exclude normal, supported uses of the system.
Our initial raft-rs contract required the host to persist state before sending
any messages. However, TiKV uses raft-rs with an optimization that allows
leaders to send some messages before persistence, which our contract excluded.
We then relaxed the contract and extended the proof to
cover these early sends.
External contracts must therefore be checked against
how real applications use the component, rather than accepted merely because
they make the proof succeed.
\fi

\section{Performance of Verified Systems}
\label{sec:perf}

We evaluate whether the verified implementations preserve the performance of the originals. Across the six systems, we find that the verified implementations generally achieve equivalent performance, while some bug fixes substantially improve performance.
All experiments run on AWS: the cluster experiments use instances with 16 vCPUs and 32\,GB of memory, and the single-machine experiments use an instance with 32 vCPUs and 64\,GB.

\para{Verified raft-rs, OpenRaft, TiKV, and smoltcp preserve original performance.}
\textcolor{black}{Porting changes 6.6\%--13.9\% of code in these four systems (Table~\ref{tab:case-study-overview}).
As shown in Appendix~\ref{sec:porting-changes},
these code changes do not affect behaviors of these systems.}

We compare the verified OpenRaft and raft-rs with their original
implementations using three replicas on separate machines and clients on a fourth
machine issuing writes to the leader. We evaluate each system with logs either
synchronized to local NVMe storage or kept in memory; the latter removes persistence
I/O to make the performance impact of code changes more visible.
We vary the number of closed-loop clients from 1 to 4,096 and report median
throughput and p99 latency. Across all configurations, the verified OpenRaft's
throughput is within $\pm4\%$ of the original's and its p99 latency within $\pm3\%$;
the verified raft-rs's throughput is within $\pm6\%$ and its p99 latency within
$\pm5\%$ (Figure~\ref{fig:openraft-performance}).

For TiKV, we set up a three-node TiKV cluster. We compare the original
TiKV with two verified versions: one using only the verified transaction layer,
and another using both the verified transaction layer and verified
raft-rs. Sysbench~\cite{sysbench} issues transactions through TiDB, while YCSB~\cite{ycsb,go-ycsb} accesses
TiKV through its transaction API.
We run each workload with 16, 64, and 256 client threads and report median
throughput and p99 latency. For both Sysbench and YCSB,
the verified versions' overall throughput and p99 latency
are within $\pm1\%$ of the original's.

For smoltcp, we compare the verified smoltcp with the original using
smoltcp's built-in benchmark~\cite{smoltcp-benchmark}, which connects smoltcp to the Linux TCP stack on the same
machine so that throughput reflects the stack's own cost. We measure throughput in
both directions across MTUs, socket buffer sizes, and network conditions
(added delay and loss).
The verified version's median throughput is within about $\pm2\%$ of the
original's in every configuration.

The detailed results of TiKV and smoltcp can be found in Appendix~\ref{sec:other-case-studies} (see Figure~\ref{fig:tikv-performance} and Figure~\ref{fig:smoltcp-performance}).

\begin{figure}[t]
\centering
\includegraphics[width=\columnwidth]{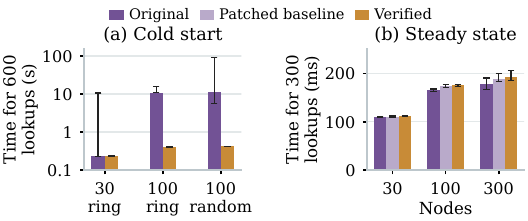}
\caption{Kademlia lookup performance: (a) cold start with two ring neighbors
or five random peers per node; (b) warmed-up random topologies.
The y-axis shows median workload time; error bars show 95\% bootstrap confidence intervals.
}
\label{fig:kad-performance}
\end{figure}

\begin{figure}[t]
\centering
\includegraphics[width=0.9\columnwidth]{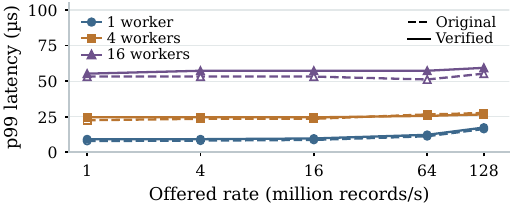}
\caption{Timely's median p99 progress latency.}
\label{fig:timely-performance}
\end{figure}

\para{Performance improvement of verified Kademlia.}
The verified Kademlia implementation includes a bug fix that directly affects lookup latency. A lookup queries peers along several paths in parallel. In the original implementation, a reply arriving after one path finishes can leave the peer marked as waiting. If another path subsequently reaches the same peer, it waits for a reply that has already arrived until the 10-second request timeout (KAD-09). We fix this behavior by marking the peer as having replied when its reply arrives, allowing subsequent paths to proceed without waiting.

We run 600 lookups, eight at a time, among 100 Kademlia nodes on a single machine,
so that lookup time reflects the protocol code rather than network delay. At cold
start, when routing tables are sparse and paths often meet at the same peers,
the original takes 10.9 seconds, most of it waiting for timeouts, while the
verified version takes 0.4 seconds (Figure~\ref{fig:kad-performance}(a)).
To isolate the cost of porting, we also compare against the original with
the same bug fix. Once the routing tables have filled, we run 300 lookups.
The verified version is within 2\% of this patched baseline
(Figure~\ref{fig:kad-performance}(b)).

\para{Performance overhead of verified Timely.}
\textcolor{black}{Timely keeps each batch of progress updates in a \texttt{SmallVec},
which relies on unsafe code that Verus cannot verify.
We replace it with a verified implementation written in safe Rust. Without
the low-level memory manipulation that the unsafe code performs, our implementation
is slightly slower.}

We compare the original Timely with the verified progress
tracking core on a single machine with 1, 4, and 16 workers. To measure
the cost of progress tracking, we submit records at a fixed rate
to a dataflow and measure progress latency, the time from submitting a
record until the frontier passes it. With one and four workers, the
verified version's p99 latency is on average at most 1.1 $\mu$s higher
than the original's. With 16 workers the overhead becomes visible: p99
latency is 4.1 $\mu$s (8\%) higher on average and up to 12\% higher
(Figure~\ref{fig:timely-performance}). To measure the cost on applications, we
run five dataflow programs with four workers; their completion times are within
2\% of the original's (Figure~\ref{fig:timely-completion} in Appendix~\ref{sec:other-case-studies}).

\vspace{-5pt}
\section{Related Work}\label{sec:related-work}

{\bf State-machine refinement.}
Many systems have been verified through refinement against abstract
specifications, including kernels~\cite{seL4,CertiKOS,Hyperkernel,Serval,Spoq,Atmosphere}, storage
systems~\cite{VeriSafeKV,Argosy}, network systems~\cite{Gravel,DNS-V}, and
distributed systems~\cite{ironfleet,automan,Anvil,Welder,Trillium,verdi,Igloo}.
A common approach uses refinement mappings or forward
simulations~\cite{refinement-mappings,forward-backward-simulations}, relating
implementation states to spec states and matching their steps.

Concurrent execution complicates the correspondence because of interleaving.
Existing methods simplify the proof through
intermediate program layers or local reasoning about threads' interactions with
shared state~\cite{Armada,CIVL,IronSync,CCAL,AtomFS,bily-rust-refinement}.
To recover atomicity from interleaved execution, CSPEC~\cite{CSPEC} and
Armada~\cite{Armada} reorder operations using movers, while
DaisyNFS~\cite{DaisyNFS} uses verified transactions to lift sequential
refinement proofs to concurrent, crash-safe executions.

\sys establishes refinement at the execution level by organizing
implementation effects into a legal spec execution. Developers need not
construct an implementation-specific relation mapping each implementation
state to a spec state or establish step-by-step correspondence. Its common contracts
accommodate spec actions split across or combined within code steps,
in both sequential and concurrent code.

\mypar{System verification.}
System properties can also be established using program logic,
including crash consistency~\cite{FSCQ,DFSCQ,Power} and distributed
correctness~\cite{Grove,Tulip}. For liveness, TaDA Live~\cite{TaDALive} proves
termination of blocking concurrent programs, while Lion~\cite{lion} reasons
over logical event logs to prove async-runtime liveness.
Symbolic execution~\cite{TPot,Klint} and bounded model
checking~\cite{jwmalloc} automate property checking for system
components. Storage systems also combine model checking with
property-based testing for lightweight
validation~\cite{VerifiedS3,S3ExpressValidation}.

\mypar{AI-assisted verification.}
LLMs have demonstrated strong capabilities in proof construction~\cite{autoverus,ExVerus,StepwiseAI,KVerus,veristruct,StarVerus,Aria}.
These capabilities are being evaluated on systems verification
benchmarks~\cite{llm-fscq,verusage,VerusWeave,SeVerus} and applied to
OS kernels~\cite{MachCSL}, software
libraries~\cite{anthropic-formal-verification}, database
engines and query accelerators~\cite{GenDB-V,JetStream}, and
protocol specifications~\cite{strelbytska2026tlaverus,amazon-lean-aurora}.
\sys addresses a more foundational problem: structuring refinement proofs for optimized
code into contracts that LLM agents can discharge. We plan to extend it into
an automated development workflow for constructing correct, high-performance systems in future.

\section{Conclusion}

Verifying real-world system implementations is challenging because performance
optimizations often make their structure diverge from abstract specs.
\sys bridges this gap with a ghost log that records implementation effects
and provides a uniform basis for proving refinement. Its common contracts
support local, LLM-assisted proofs while giving developers a focused set of
verification requirements to audit. Our case studies across six real-world
systems demonstrate that this approach can verify diverse components and
uncover bugs.

\bibliographystyle{plain}
\bibliography{references}

\clearpage
\onecolumn
\appendix
\section{Bug Findings}\label{sec:bug-findings}

\begingroup
\small
\setlength{\tabcolsep}{4pt}
\begin{longtable}{@{}p{0.12\textwidth}p{0.08\textwidth}p{\dimexpr0.80\textwidth-4\tabcolsep\relax}@{}}
\caption{Bugs in the verified components.
}
\label{tab:bug-findings}\\
\toprule
System & ID & Bug description \\
\midrule
\endfirsthead
\multicolumn{3}{l}{\small\emph{Table \ref{tab:bug-findings} continued.}}\\
\toprule
System & ID & Bug description \\
\midrule
\endhead
\midrule
\multicolumn{3}{r}{\small\emph{Continued on next page.}}\\
\endfoot
\bottomrule
\endlastfoot
raft-rs & R-01 & After a leader loses leadership, delayed heartbeat responses for a reused read
    context can falsely confirm a pending read, causing the old leader to return stale data
    (\href{https://github.com/tikv/raft-rs/issues/600}{Issue \#600}). \\
    raft-rs & R-02 & After a crash, the persisted commit index can lag behind the applied index.
    Although raft-rs accepts this state on restart, the first \texttt{advance} panics,
    leaving the node in a crash loop (\href{https://github.com/tikv/raft-rs/pull/492}{PR \#492}). \\
    raft-rs & R-03 & The leader accesses the first entry of a ReadIndex request without checking
    whether it exists. A request with an empty entry list therefore crashes the leader
    (\href{https://github.com/tikv/raft-rs/issues/595}{Issue \#595}). \\
    raft-rs & R-04 & A new node at term zero can panic when rejecting a pre-vote: it constructs a
    reply with term zero, which the message-sending code rejects
    (\href{https://github.com/tikv/raft-rs/issues/511}{Issue
    \#511}). \\
    raft-rs & R-05 & After being removed from the cluster, a leader fails to step down. When it later
    persists or commits an entry, it may access its deleted progress record and panic
    (\href{https://github.com/tikv/raft-rs/pull/584}{PR \#584}). \\
    raft-rs & R-07 & A removed node can still be asked to start an election. If it wins, it accesses
    its deleted progress record and panics. \\
    raft-rs & R-08 & After persisting a snapshot but before applying it, a node can start an election
    and scan log entries already removed by the snapshot, causing a panic. \\
    \addlinespace
OpenRaft & OR-01 & A stale replication stream can combine old entries with a newer term's commit,
    causing a follower to commit and apply an entry that other replicas have overwritten
    (\href{https://github.com/databendlabs/openraft/issues/2245}{Issue \#2245}). \\
    OpenRaft & OR-02 & A restored leader can reuse the ID of a lost entry, so replicas may apply
    different values; the restart obligation fails
    (\href{https://github.com/databendlabs/openraft/issues/2167}{Issue \#2167}). \\
    OpenRaft & OR-03 & A leader can change membership before committing an entry in its term.
    Different leaders may then commit conflicting configurations, allowing replicas to commit
    different entries at the same position
    (\href{https://github.com/databendlabs/openraft/pull/2194}{PR \#2194}). \\
    OpenRaft & OR-04 & Installing a snapshot beyond the local log can trigger an incorrect log-ID
    assertion and crash the node. \\
    \addlinespace
TiKV txn & TX-01 & A delayed pessimistic lock request can acquire a lock after its transaction
    has committed. A subsequent rollback of that lock causes TiKV to panic
    (\href{https://github.com/pingcap/tidb/issues/43540}{Issue \#43540}). \\
    TiKV txn & TX-02 & A pessimistic async or one-phase commit can use a timestamp below a version
    the transaction observed after acquiring its lock, causing its update to be hidden by that
    version. \\
    TiKV txn & TX-03 & A pessimistic one-phase commit can overwrite another transaction's rollback
    record, allowing subsequent requests to commit the rolled-back transaction. \\
    \addlinespace
Kademlia & KAD-01 & Kademlia does not check whether a peer's response matches the request, so a
    GET can return a record for another key and a PUT can succeed on an incorrect acknowledgement. \\
    Kademlia & KAD-02 & During bootstrap, a delayed reply from an earlier phase can be counted as a
    successful response to a later phase's request. \\
    Kademlia & KAD-03 & When a PUT specifies the same destination more than once, Kademlia counts
    the duplicates toward the quorum but contacts the peer only once, causing the PUT to fail
    even if every distinct destination acknowledges it. \\
    Kademlia & KAD-04 & A background job can act on an outdated record, deleting its fresh
    replacement or republishing the old value. \\
    Kademlia & KAD-05 & A record with less than one second of remaining lifetime is sent with a zero
    TTL, which the receiver interprets as no expiration. \\
    Kademlia & KAD-06 & When the local TTL limit is disabled, Kademlia discards the expiration time
    supplied by the sender and stores the received record without expiration
    (\href{https://github.com/libp2p/rust-libp2p/pull/6728}{PR \#6728}). \\
    Kademlia & KAD-07 & When the provider list is full, \texttt{start\_providing} can return success
    without retaining the local provider record, preventing its later republication. \\
    Kademlia & KAD-08 & When finding the closest peers, Kademlia can visit the same bucket twice and
    return a peer more than once. \\
    Kademlia & KAD-09 & After a query path finishes, a peer's reply may leave its shared status as
    waiting. Later paths then wait for a reply that has already arrived, stalling the lookup
    until timeout. \\
    Kademlia & KAD-10 & Setting a background job's interval to zero or an excessively large value can
    crash the node instead of being rejected as invalid configuration. \\
    Kademlia & KAD-11 & An excessively large pending timeout is accepted by configuration but can
    overflow and crash the node when a peer connects to a full routing bucket. \\
    Kademlia & KAD-12 & If the local record TTL is configured to an excessively large value, an
    ordinary request from a peer can overflow the expiration-time calculation and crash the node. \\
    Kademlia & KAD-13 & After \texttt{stop\_providing} removes a local provider record, an ongoing
    publication query can still announce the node as a provider. \\
    Kademlia & KAD-14 & A failed connection can mark a peer as failed while a request to it is still
    in flight. Its later reply is reported to the application even though the query counts the
    peer as failed. \\
    \addlinespace
smoltcp & TCP-01 & A large RTT sample can overflow the estimator, crashing debug builds or
    causing release builds to use an excessive retransmission timeout. \\
    smoltcp & TCP-02 & An excessively large keep-alive interval overflows the deadline calculation,
    crashing debug builds and producing an incorrect deadline in release builds
    (\href{https://github.com/smoltcp-rs/smoltcp/issues/1235}{Issue \#1235}). \\
    smoltcp & TCP-03 & A transmit buffer larger than 2 GiB can hold more data than the sequence-number
    calculation supports, causing the node to panic when an acknowledgement arrives. \\
    smoltcp & TCP-04 & Applying window scaling to the SYN window lets a peer send data beyond the
    receive buffer, causing the node to panic
    (\href{https://github.com/smoltcp-rs/smoltcp/issues/1227}{Issue \#1227}). \\
    smoltcp & TCP-05 & During simultaneous open, receiving the peer's SYN before the first outgoing
    packet can make the receive-window calculation underflow and crash the node
    (\href{https://github.com/smoltcp-rs/smoltcp/pull/1223}{PR \#1223}). \\
    smoltcp & TCP-06 & If a segment's payload extends beyond the receive window, smoltcp can discard
    the excess data but still accept its FIN, causing the application to see EOF before receiving
    all data
    (\href{https://github.com/smoltcp-rs/smoltcp/issues/1228}{Issue \#1228}). \\
    smoltcp & TCP-07 & Closing a socket before its handshake completes can prevent the handshake from
    completing or leave the peer unaware that the connection was closed
    (\href{https://github.com/smoltcp-rs/smoltcp/issues/1233}{Issue \#1233}). \\
    smoltcp & TCP-08 & Fast retransmission can send previously unsent data beyond the peer's receive
    window because it does not limit the retransmitted segment to data already in flight
    (\href{https://github.com/smoltcp-rs/smoltcp/issues/1234}{Issue \#1234}). \\
    smoltcp & TCP-09 & After a failed fast retransmission, a keep-alive can send a zero byte at the
    sequence number of unacknowledged data, causing the peer to receive corrupted data
    (\href{https://github.com/smoltcp-rs/smoltcp/pull/1216}{PR \#1216}). \\
    smoltcp & TCP-10 & An ACK for data that has not yet been sent is accepted, causing the data to be
    removed from the send buffer and never delivered
    (\href{https://github.com/smoltcp-rs/smoltcp/issues/1231}{Issue \#1231}). \\
    smoltcp & TCP-11 & After receiving a peer's FIN, smoltcp still accepts and delivers subsequent data
    to the application, allowing it to read past the end of the stream
    (\href{https://github.com/smoltcp-rs/smoltcp/issues/1232}{Issue \#1232}). \\
    smoltcp & TCP-12 & With a 1 GiB receive buffer, smoltcp advertises an invalid window scale, causing
    the peer to interpret its receive window as half its intended size and limiting throughput. \\
    smoltcp & TCP-13 & A socket created with a nonempty receive buffer can return its contents as
    received data while still closed, even though no peer sent them. \\
    \addlinespace
Timely & TM-01 & Records sent with an empty capability set can remain buffered in an exchange and
    never be delivered because their flush is not forwarded. \\
    \end{longtable}

\begin{longtable}{@{}p{0.12\textwidth}p{0.08\textwidth}p{\dimexpr0.80\textwidth-4\tabcolsep\relax}@{}}
\caption{Bugs in external code that violates the verified components' contracts.}
\label{tab:external-bug-findings}\\
\toprule
System & ID & Bug description \\
\midrule
\endfirsthead
\multicolumn{3}{l}{\small\emph{Table \ref{tab:external-bug-findings} continued.}}\\
\toprule
System & ID & Bug description \\
\midrule
\endhead
\midrule
\multicolumn{3}{r}{\small\emph{Continued on next page.}}\\
\endfoot
\bottomrule
\endlastfoot
raft-rs & R-09 & An uninitialized peer can grant a vote without persisting it. After a restart, it
    may vote again in the same term, allowing two leaders
    (\href{https://github.com/tikv/tikv/issues/3572}{Issue \#3572};
    \href{https://github.com/tikv/tikv/issues/9579}{Issue \#9579}). \\
    TiKV txn & TX-04 & If a TiDB instance loses its GC lease while a transaction is active, GC can
    remove a conflicting delete record. The transaction can then commit and resurrect the
    deleted row (\href{https://github.com/pingcap/tidb/issues/69833}{Issue \#69833}). \\
    TiKV txn & TX-05 & If a one-phase commit response is lost and a retry falls back to two-phase
    commit, the client can report an ordinary failure even though the transaction has committed.
    An application retry can then execute the transaction twice
    (\href{https://github.com/tikv/client-go/issues/2062}{Issue \#2062}). \\
    OpenRaft & OR-05 & A reply to an earlier replication request can be mistaken for an acknowledgement
    of a later request, allowing a read to complete before a quorum confirms the leader and return
    stale data
    (\href{https://github.com/databendlabs/openraft/issues/2246}{Issue \#2246}). \\
    Kademlia & KAD-15 & A client-mode peer can be mistaken for a server and added to the routing table,
    causing later lookups to contact a peer that cannot answer their requests. \\
    smoltcp & TCP-14 & smoltcp's \texttt{Instant::now()} uses wall-clock time despite the socket's
    monotonic-clock requirement. A backward clock adjustment delays retransmissions and other TCP
    timers. \\
    \end{longtable}
\endgroup

\twocolumn
\section{Distributed Composition Theorem}
\label{sec:composition-theorem}

This appendix states the theorem behind the composition argument in
\S\ref{sec:composition}. The theorem is part of \sys's common library
(Table~\ref{tab:common-library}) and lifts the per-node guarantees
established by the verification contracts
(\S\ref{sec:verification-contracts}) to the distributed spec.

Let $\mathbf{H}$ and $\mathbf{T}$ denote the nodes' logs and ticket maps.
$\logsrefine(\mathbf{H},\mathbf{T})$ requires each node to satisfy
$\groupvalid$ and $\loglegal$, while
$\mathrm{ValidSchedule}(\mathbf{H},\mathbf{T},\sigma)$ requires $\sigma$
to preserve local segment orders and message dependencies.
Starting from the distributed initial state $d_0$, the composition theorem
shows that executing the $m$ segments in $\sigma$ produces a legal spec
execution:\par
\begingroup\small
\begin{equation*}
\begin{aligned}
\forall\,\mathbf{H},\mathbf{T},\sigma.\;
&\mathrm{Init}_{D}(d_0) \land \logsrefine(\mathbf{H},\mathbf{T})
 \land \mathrm{ValidSchedule}(\mathbf{H},\mathbf{T},\sigma) \\
&\Longrightarrow \forall\,0\leq i<m.\;\mathrm{Next}_{D}(d_i,d_{i+1}).
\end{aligned}
\end{equation*}
\endgroup
Here $\mathrm{Init}_{D}$ and $\mathrm{Next}_{D}$ are the initial-state and
step predicates of the distributed spec, and $d_i$ is the state after the
first $i$ scheduled segments. The local verification contracts thus compose
into a guarantee about the entire distributed execution, completing the
refinement proof.

\section{Common Verification Library}\label{sec:common-library}

\sys provides a common verification library shared across the case studies.
Developers reuse its ghost-state interfaces, grouping lemmas, and composition
theorems, while supplying protocol-specific specifications and proofs.
This separates reusable proof infrastructure from reasoning about each
system's behavior. Table~\ref{tab:common-library} summarizes the library's
components and size.

\begin{table}[!htbp]
\centering
\small
\setlength{\tabcolsep}{4pt}
\begin{tabular*}{\columnwidth}{@{\extracolsep{\fill}}p{0.24\columnwidth}p{0.53\columnwidth}r@{}}
\toprule
Component & What the library provides & LoC \\
\midrule
Log core & Ghost state interfaces and supporting lemmas. & 3,447 \\
Grouping & Lemmas for valid grouping of interleaved events into segments. & 4,068 \\
Composition & Theorems that combine node logs into legal distributed executions. & 2,257 \\
\midrule
Total & & 9,772 \\
\bottomrule
\end{tabular*}
\caption{Selected common library components and their size.}
\label{tab:common-library}
\end{table}

\section[Auditing Refinement Proofs: A raft-rs Example]{\raggedright
Auditing Refinement Proofs: \mbox{A raft-rs Example}}
\label{sec:human-auditing}

\begingroup
\raggedbottom
\definecolor{auditKeyword}{HTML}{47747A}
\lstset{
  language={},
  basicstyle=\fontsize{9}{10.5}\selectfont\ttfamily,
  columns=fullflexible, keepspaces=true,
  numbers=none, frame=none,
  xleftmargin=0pt, xrightmargin=0pt,
  showstringspaces=false, breaklines=false,
  aboveskip=6pt, belowskip=6pt,
  keywordstyle=\color{auditKeyword},
  commentstyle=\color{gray!80!black}\itshape,
  morecomment=[l]{//},
  morekeywords={pub,open,spec,fn,let,if,else,mut,ensures,as},
  mathescape=false
}

\begin{figure}[t]
\begin{lstlisting}[columns=fixed,basewidth=0.5em]
// m.msg_type == MessageType::MsgAppend
// 0 <= i < msg_view_count(m)
pub open spec fn append_msg_view(
  voters: Set<u64>, m: Message, i: int,
) -> LRaftMessage {
  let has_entry = m.entries@.len() > 0;
  LRaftMessage::AppendEntries {
    term         : m.term as int,
    leader       : rank(voters, m.from),
    prev_index   : m.index + i,
    prev_term    : if i == 0 {
                     m.log_term as int
                   } else {
                     m.entries@[i - 1].term as int
                   },
    entry_term   : if has_entry {
                     m.entries@[i].term as int
                   } else {
                     0int
                   },
    value        : if has_entry {
                     entry_value(m.entries@[i])
                   } else {
                     0int
                   },
    entry_change : if has_entry {
                     entry_change(
                       voters, m.entries@[i]
                     )
                   } else {
                     LConfChange::NoChange
                   },
    has_entry    : has_entry,
    leader_commit: m.commit as int,
    read_ctx     : 0int,
  }
}
\end{lstlisting}
\caption{The message view for raft-rs's AppendEntries messages. Each call
constructs one logical message from the actual message.}
\label{fig:auditing-append-msg-view}
\end{figure}

Refinement requires a legal spec execution with the same externally observable
behavior as the implementation (\S\ref{sec:state-machine-refinement}).
$\iomatch$ relates the implementation's I/O to the log, while
log--spec conformance establishes a legal spec explanation
for the logged behavior. The
verifier checks both relationships over logical values supplied by the I/O view
function, which converts actual messages into spec messages.

The view function is the only connection between actual observable behavior and
the behavior checked by the verifier. For example, a fake view function that
reads from the ghost log rather than actual I/O could make the $\iomatch$
check trivially true. The proof could then pass without checking the
implementation's actual observable behavior.

Human review therefore checks two aspects of this connection: whether the view
faithfully interprets real messages, and whether these messages come from the
implementation's real I/O. With this connection established, the verifier checks
the remaining obligations to establish refinement. We use raft-rs's network
messages to illustrate how to perform these checks.

\mypar{Auditing the I/O view.}
We first examine how the view interprets message contents.
In raft-rs, an actual
AppendEntries message can carry several entries, while the spec's AppendEntries
message carries at most one. The view therefore expands a batch into multiple
logical messages, each carrying one entry. For example, a batch containing two
entries after log position 10 is interpreted as follows:

\begin{lstlisting}[mathescape=true,morekeywords={}]
Actual message: prev_index = 10, entries = [$e_1$, $e_2$]

Logical message 1: prev_index = 10, entry = $e_1$
Logical message 2: prev_index = 11, entry = $e_2$
\end{lstlisting}

Figure~\ref{fig:auditing-append-msg-view} shows the view function, which takes
an actual message \texttt{m} and constructs a logical message for its entry at
index \texttt{i}. For the batch above, \texttt{i = 0} produces the message
carrying $e_1$, and \texttt{i = 1} produces the message carrying $e_2$.
Reviewers audit this function field by field, checking how each spec field is
obtained from the actual message.

Some fields use basic conversions and views provided by Verus, such as
converting \texttt{u64} to \texttt{int} or \texttt{nat} with \texttt{as}, or
viewing \texttt{Vec<T>} as \texttt{Seq<T>} through \texttt{@}. These need no
per-implementation review, and reusable helpers from our common library can be
audited once for all cases. Other fields call custom views for node identities
(\texttt{rank}), commands (\texttt{entry\_value}), or membership changes
(\texttt{entry\_change}). These views ultimately build on basic type
representations, but their mapping logic requires human review. The audit thus
focuses on which concrete fields are selected and how their values are
interpreted and combined into spec fields.

For example, the logical message's \texttt{term} must come from \texttt{m.term},
and its entry fields must describe entry \texttt{i} of \texttt{m.entries}. Splitting a
batch must also preserve its entry order by correctly identifying each entry's
predecessor. For the first entry, \texttt{prev\_index} and \texttt{prev\_term}
come from the message's predecessor information, \texttt{m.index} and
\texttt{m.log\_term}. For each subsequent entry, they identify the preceding
entry in the batch. The same field-by-field review applies to other message
types.

\mypar{Auditing the I/O boundary.}
The second check concerns the source of the view's inputs: the I/O records used
by $\iomatch$ must capture actual incoming and outgoing messages. In
raft-rs, the host performs network I/O and reaches the protocol only through
\texttt{RawNode}, which wraps the protocol state \texttt{Raft}, containing \texttt{RaftCore}. The I/O records therefore live in \texttt{RawNode}: \texttt{sent} records the messages it hands to the host, and \texttt{recvd} records the message the host passes in.

On the send side, \texttt{RaftCore::send} only appends a message to \texttt{Raft.msgs}, a queue of outgoing messages. The host collects them by calling \texttt{RawNode::ready()}, which drains the queue into the \texttt{Ready} it returns. We route this drain through a private wrapper, \texttt{hand\_out}, so that messages are recorded exactly when \texttt{RawNode} hands them to the host. Its contract (\texttt{self} is the \texttt{RawNode}) states that the returned messages are the queue's previous contents, that the queue is left empty, and that they are appended to \texttt{self.sent}:

\noindent\begin{minipage}{\linewidth}
\begin{lstlisting}
fn hand_out(&mut self) -> (out: Vec<Message>)
    ensures
        out@ == old(self).raft.msgs@,
        self.raft.msgs@.len() == 0,
        self.sent@ == old(self).sent@ + out@,
\end{lstlisting}
\end{minipage}

On the receive side, the host hands each incoming message to
\texttt{RawNode::step}. Its contract ensures that the same message is appended
to the incoming I/O record, \texttt{self.recvd}:

\noindent\begin{minipage}{\linewidth}
\begin{lstlisting}
pub fn step(&mut self, m: Message) -> Result<()>
    ensures
        self.recvd@ == old(self).recvd@ + seq![m],
\end{lstlisting}
\end{minipage}

Reviewers check that every \texttt{RawNode} method that returns messages to the host (\texttt{ready} and \texttt{advance}) obtains them through \texttt{hand\_out}, and that incoming messages enter only through \texttt{step}. A lint enforces that the records are extended nowhere else. Together with the view audit, these checks connect actual I/O to the proof; the verifier checks the remaining obligations to establish refinement.
\endgroup

\section{Additional Performance Results}\label{sec:other-case-studies}

\par\medskip\noindent\begin{minipage}{\columnwidth}
\centering
\includegraphics[width=0.96\columnwidth]{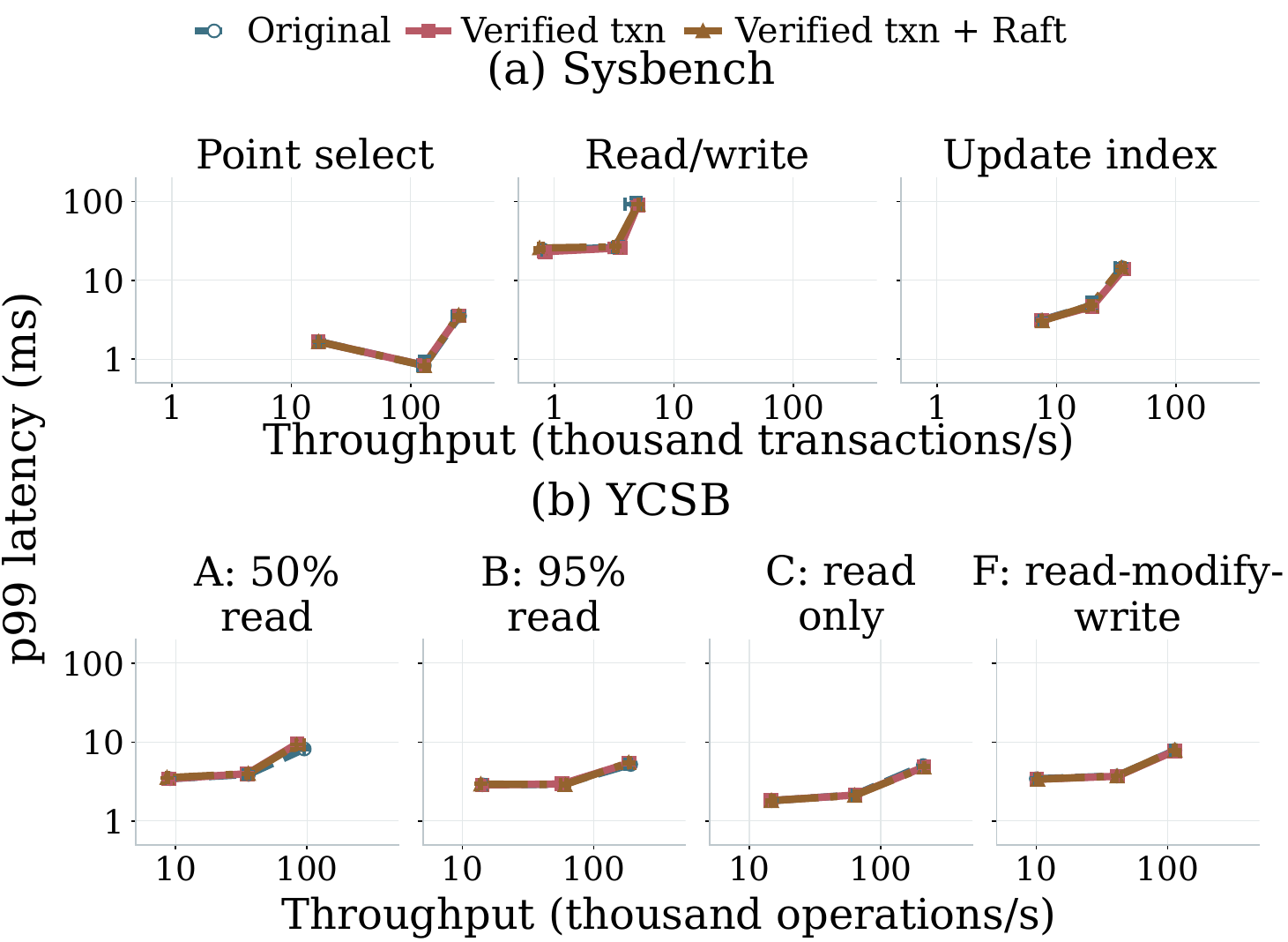}
\captionof{figure}{TiKV throughput and p99 latency on Sysbench and YCSB workloads.
Verified txn + Raft includes both the verified transaction and raft-rs modules.
Each point
represents a client concurrency of 16, 64, or 256. Points show the median of
three runs and error bars show the range.}
\label{fig:tikv-performance}
\end{minipage}\par

\par\medskip\noindent\begin{minipage}{\columnwidth}
\centering
\includegraphics[width=0.96\columnwidth]{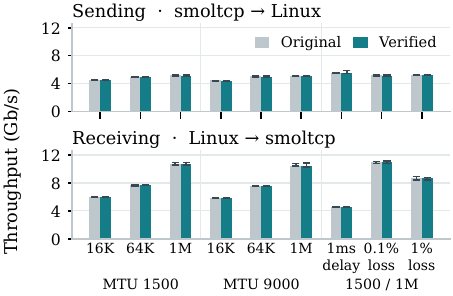}
\captionof{figure}{smoltcp throughput against Linux TCP. Bars show the median of ten
runs; error bars show 95\% bootstrap confidence intervals. For delay and loss,
the MTU is 1500 and the socket buffer is 1 MiB. Delay and loss are applied to
packets sent by Linux.}
\label{fig:smoltcp-performance}
\end{minipage}\par

\clearpage
\onecolumn
\begin{center}
\begin{minipage}{0.48\textwidth}
\centering
\includegraphics[width=0.96\columnwidth]{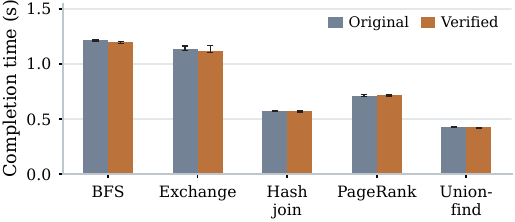}
\captionof{figure}{Timely completion time on a single machine: median completion time
of five dataflow workloads with four workers.}
\label{fig:timely-completion}
\end{minipage}\par
\end{center}

\section{Changes to the Original Code}\label{sec:porting-changes}

Table~\ref{tab:porting-changes} summarizes the changes we make to the original
code of the six systems. We distinguish adaptations that make the code
amenable to verification from fixes that correct its behavior.

\begingroup
\centering
\small
\setlength{\tabcolsep}{5pt}
\renewcommand{\arraystretch}{1.15}
\newcommand{\rr}{\raggedright\hspace{0pt}}
\begin{tabular}{@{}p{0.185\textwidth}p{0.32\textwidth}p{0.305\textwidth}p{0.12\textwidth}@{}}
\toprule
\textbf{Category} & \textbf{Change} & \textbf{Reason} & \textbf{Systems} \\
\specialrule{\heavyrulewidth}{\aboverulesep}{\belowrulesep}
\multicolumn{4}{@{}c@{}}{\textbf{\textit{Adaptations for verification}}} \\
\midrule
\multirow{6}{=}{\rr Syntax rewrites}
  & \rr Iterator chains, closures, and \texttt{Option} combinators become loops and \texttt{match}
  & \rr Verus rejects them or cannot prove what they compute
  & \rr All \tabularnewline
\cmidrule[0.2pt](l){2-4}
  & \rr Field accesses through \texttt{Deref} become direct accesses
  & \rr Verus cannot reason about accesses through \texttt{Deref}
  & \rr All but smoltcp \tabularnewline
\cmidrule[0.2pt](l){2-4}
  & \rr Generic parameters are fixed to one configuration
  & \rr Verus rejects generic associated types
  & \rr OpenRaft \tabularnewline
\midrule
\multirow{5}{=}{\rr Restructuring for proofs}
  & \rr Return values and intermediate results are given names
  & \rr Naming values lets contracts refer to them explicitly
  & \rr All \tabularnewline
\cmidrule[0.2pt](l){2-4}
  & \rr Private fields are made visible
  & \rr Proofs need to access private fields in other modules
  & \rr All but Timely \tabularnewline
\cmidrule[0.2pt](l){2-4}
  & \rr Long functions are split into helpers
  & \rr Splitting functions makes their proofs more manageable
  & \rr smoltcp \tabularnewline
\midrule
\multirow{2}{=}{\rr External dependencies}
  & \rr Code from external crates is supplied inside our crate, and import paths point to it
  & \rr Verus checks one crate at a time
  & \rr All \tabularnewline
\midrule
\multirow{2}{=}{\rr Diagnostics turned off}
  & \rr Logging is disabled
  & \rr The external logging library is not linked
  & \rr raft-rs, OpenRaft \tabularnewline
\cmidrule[0.2pt](l){2-4}
  & \rr Debug-only self-checks are removed
  & \rr The checks are proved as invariants instead
  & \rr OpenRaft \tabularnewline
\midrule
\multirow{2}{=}{\rr Lock primitives replaced}
  & \rr Mutexes become locks from Verus's standard library
  & \rr The original mutex has no spec in Verus
  & \rr TiKV \tabularnewline
\midrule
\multirow{2}{=}{\rr Data structures replaced}
  & \rr \texttt{SmallVec} becomes a verified safe container
  & \rr The original uses unsafe code
  & \rr Timely \tabularnewline
\cmidrule[0.2pt](l){2-4}
  & \rr An uninitialized array becomes a \texttt{Vec}
  & \rr The original uses unsafe code
  & \rr raft-rs \tabularnewline
\specialrule{\heavyrulewidth}{\aboverulesep}{\belowrulesep}
\multicolumn{4}{@{}c@{}}{\textbf{\textit{Correctness fixes}}} \\
\midrule
\multirow{3}{=}{\rr Logic changed}
  & \rr Bugs found by verification are fixed
  & \rr The proof cannot proceed otherwise
  & \rr All \tabularnewline
\cmidrule[0.2pt](l){2-4}
  & \rr Invalid inputs are rejected instead of warned about
  & \rr The proof requires valid inputs
  & \rr Timely \tabularnewline
\bottomrule
\end{tabular}
\captionof{table}{Changes to the original code of the six systems.}
\label{tab:porting-changes}
\par\endgroup

\end{document}